\documentclass[pra,aps,10pt,twocolumn,floatfix,superscriptaddress,
notitlepage,longbibliography]{revtex4-2}

\usepackage[T1]{fontenc}
\usepackage[utf8]{inputenc}
\usepackage{graphicx,xcolor}
\usepackage{amsmath,amssymb,amsfonts}
\usepackage{quantikz}
\usetikzlibrary{quantikz2}
\usepackage{amsthm}

\usepackage{bm}
\usepackage[linesnumbered,ruled,vlined]{algorithm2e}
\usepackage[colorlinks=true,citecolor=blue,linkcolor=magenta,urlcolor=blue]{hyperref}
\usepackage{braket}
\usepackage{tikz}
\usepackage{booktabs}
\usepackage{multirow}
\usepackage{siunitx}
\usepackage{eurosym}

\newtheorem{proposition}{Proposition}
\newtheorem{remark}{Remark}

\begin{document}

\title{Exact Quadratic Functional Boosting for IQP Circuit Born Machines}

\author{Emiliano Tolotti}
\email{emiliano.tolotti@unitn.it}
\affiliation{Department of Information Engineering and Computer Science, University of Trento, Via Sommarive 9, 38123 Trento, Italy}

\author{Oriol Balló-Gimbernat}
\email{oriol.ballo@eurecat.org}
\affiliation{Eurecat, Centre Tecnològic de Catalunya, Barcelona, Spain}
\affiliation{Centre de Visió per Computador (CVC), Barcelona, Spain}
\affiliation{Universitat Autònoma de Barcelona (UAB), Barcelona, Spain}

\author{Laia Domingo}
\affiliation{Centre de Visió per Computador (CVC), Barcelona, Spain}
\affiliation{Universitat Autònoma de Barcelona (UAB), Barcelona, Spain}

\author{Enrico Blanzieri}
\affiliation{Department of Information Engineering and Computer Science, University of Trento, Via Sommarive 9, 38123 Trento, Italy}
\affiliation{INFN-TIFPA, Trento Institute for Fundamental Physics and Applications, Trento, Italy}

\author{Fernando Vilariño}
\affiliation{Centre de Visió per Computador (CVC), Barcelona, Spain}
\affiliation{Universitat Autònoma de Barcelona (UAB), Barcelona, Spain}

\date{\today}

\begin{abstract}
Instantaneous quantum polynomial-time (IQP) circuits can be trained classically and then sampled on quantum hardware, while certain families are conjectured to be classically hard to sample. Shallow IQP circuits with hardware-native connectivity are therefore practical quantum circuit Born machines (QCBMs) for near-term processors, although a single shallow circuit often fails to model complex distributions. Ensembles of shallow circuits add expressivity without adding depth, but first-order Frank--Wolfe boosting is degenerate for the squared maximum mean discrepancy (MMD), since its linear minimization oracle is solved by a point mass. Here we show that the residual objective for a prescribed mixing weight has a closed form, because the squared MMD is exactly quadratic in distribution space. The resulting dual-MMD loss balances attraction to the data, repulsion from the current ensemble and a self-energy term that penalizes point-mass solutions. For IQP-QCBMs, every term reduces to classically estimable Pauli-$Z$ moments, so training never samples the quantum circuit. On 20-qubit benchmarks, fully corrective ensembles of sparse shallow IQP-QCBMs reduce the exact total variation distance by up to 83\% relative to compute-matched single-circuit baselines. On a 54-qubit quantum processor, the fully corrective ensemble keeps balanced mode coverage and nearly halves the mean Hamming distance to the nearest target mode relative to its first component. The residual objective is exact for any kernel, and classical training extends to any shift-invariant kernel and any circuit whose Pauli-$Z$ moments can be estimated classically.
\end{abstract}

\maketitle

\begin{figure*}[t]
\centering
\includegraphics[width=\textwidth]{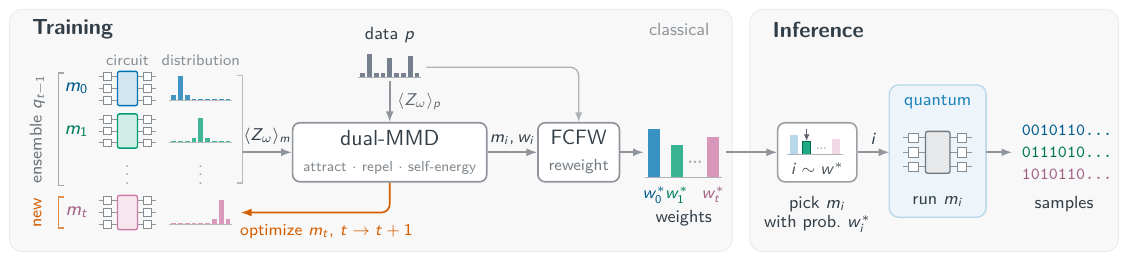}
\caption{Exact quadratic functional boosting of IQP circuit Born machines. Training (classical): boosting adds IQP components $m_0, m_1, \dots, m_t$ sequentially. Each new component $m_t$ minimizes the dual-MMD loss, the exact squared-MMD residual against the current ensemble $q_{t-1}$. The loss uses classically estimated Pauli-$Z$ moments $\langle Z_\omega\rangle_m$ and $\langle Z_\omega\rangle_p$ to balance attraction to the data $p$, repulsion from $q_{t-1}$, and a self-energy term. The fully corrective Frank--Wolfe (FCFW) step then uses the trained components $m_i$, sequential weights $w_i$, and data $p$ to refit the mixture weights to $w_i^\ast$ on the probability simplex. Inference: each shot classically draws an index $i \sim w^\ast$ (picking $m_i$ with probability $w_i^\ast$) and runs only circuit $m_i$ on the quantum processor (blue) to generate samples.}
\label{fig:overview}
\end{figure*}

\section{Introduction}
Quantum circuit Born machines (QCBMs)~\cite{liu2018differentiable} are quantum generative models that represent probability distributions implicitly through the Born rule. Shallow QCBMs are particularly attractive for near-term quantum hardware because their limited depth reduces gate counts and exposure to noise. At the same time, certain shallow circuit families are believed to generate distributions that remain difficult to sample classically~\cite{huangLearningShallowQuantum2024, wuQuantumAdvantageAdaptive2026}, making them a natural candidate for quantum generative modeling in the noisy intermediate-scale quantum (NISQ) regime~\cite{preskillQuantumComputingNISQ2018}.

We focus on instantaneous quantum polynomial-time (IQP) circuits~\cite{shepherd2009temporally}, a family of circuits consisting of Hadamard layers surrounding a commuting $Z$ diagonal unitary. Recent work has highlighted a potential trade-off between classical trainability and anticoncentration-based sampling hardness in quantum generative models~\cite{herbst2025limitsquantumgenerativemodels}. The scope of this trade-off remains under study: sparse IQP families can be both classically hard to sample and trainable at low-weight frequencies~\cite{shen_characterizing_2026}. IQP circuits are nevertheless well suited to our setting for two reasons. First, the Pauli-\(Z\) moments appearing in our training objective admit efficient classical estimation through Van den Nest's theorem~\cite{nestSimulatingQuantumComputers2010}, allowing optimization without quantum-circuit sampling. Second, output sampling from suitable IQP circuit families is conjectured to be classically difficult even at shallow depth~\cite{bremner_classical_2011,marshall_improved_2024,nakataDiagonalQuantumCircuits2014}. This combination enables a train-classically, deploy-quantum workflow while retaining connections to quantum computational advantage~\cite{recio-armengolTrainClassicalDeploy2026}.

A single shallow QCBM may lack the expressivity to capture highly complex and multimodal distributions. For IQP circuits this limitation is structural, although adding hidden ancilla qubits provides universality~\cite{kurkin_universality_2025}. Increasing expressivity via circuit depth is also not always desirable on near-term hardware, as it increases both noise sensitivity and optimization difficulty~\cite{mcclean2018barren, laroccaBarrenPlateausVariational2025, preskillQuantumComputingNISQ2018}. An alternative is to increase expressivity through ensembles of shallow models, as a uniform mixture of IQP circuits corresponds to an IQP circuit with hidden ancilla qubits~\cite{lee_trainability_2026}, and such mixtures have recently been trained for generative modeling~\cite{slim2026iqpbornmachinecalorimeter,lee_trainability_2026}. While ensemble methods are well established for supervised quantum learning~\cite{abbasQuantumEnsemblesQuantum2020,pmlr-v119-arunachalam20a,chenQuantumEnsembleLearning2025}, sequentially boosting an unsupervised quantum generative ensemble with learned weights and an explicit diversity penalty remains comparatively unexplored.

Constructing a generative ensemble sequentially requires optimization over the probability simplex. A natural approach is functional boosting via the Frank--Wolfe algorithm~\cite{frank1956algorithm}, which adds a new component by minimizing a first-order linearization of the loss. For the squared Maximum Mean Discrepancy (MMD)~\cite{gretton2012kernel}, however, the first-order linear minimization oracle admits a Dirac distribution as its optimal solution. Consequently, first-order boosting introduces a structural preference for highly concentrated distributions, since nothing in the oracle penalizes a point-mass component.

In this work, we propose a boosting framework for QCBM ensembles trained with the squared MMD (Fig.~\ref{fig:overview}). Since the squared MMD is quadratic in distribution space, the first-order Frank--Wolfe residual can be replaced with an exact objective for a prescribed mixing weight. The resulting regularized dual-MMD objective combines attraction toward the target distribution, repulsion from previously learned ensemble components, and a positive self-energy term that strictly penalizes point-mass solutions. We then show how this closed-form residual can be optimized efficiently for IQP-QCBMs using classically estimable Pauli-$Z$ moments, decoupling the classical training process from quantum sampling at inference time.

We demonstrate the practical effectiveness of this approach on Bernoulli-mixture and Hopfield Boltzmann datasets, where the method substantially improves the generative performance of shallow IQP-QCBMs. Across the 20-qubit targets, fully corrective ensembles of sparse (heavy-hex and 2D grid) circuits reduce the mean exact total variation distance by up to \(83\%\) relative to compute-matched single-circuit baselines. On a 54-qubit quantum processor, the fully corrective ensemble reduces the mean Hamming distance to the nearest target mode from \(19.53\) for its first component to \(10.56\) while maintaining substantially more balanced mode coverage.

\section{Background}
\label{sec:background}
This section introduces IQP circuit Born machines, the squared MMD and its Pauli-$Z$ form, and the Frank--Wolfe view of functional boosting.

\subsection{Quantum Circuit Born Machines and IQP Circuits}
\label{sec:background-iqp}
A QCBM on \(n\) qubits defines a probability distribution over the Boolean hypercube \(\{0,1\}^n\) through the Born rule,
\begin{equation}
p_{\boldsymbol{\theta}}(x) = \left| \langle x| U_G(\boldsymbol{\theta}) |0^n\rangle \right|^2.
\label{eq:qcbm-born-rule}
\end{equation}

We focus on IQP-based QCBMs~\cite{shepherd2009temporally} of the form
\begin{equation}
U_G(\boldsymbol{\theta}) = H^{\otimes n} D_G(\boldsymbol{\theta}) H^{\otimes n}, \label{eq:iqp-unitary}
\end{equation}
where \(D_G(\boldsymbol{\theta})\) is diagonal in the computational basis and consists of mutually commuting parameterized \(Z\)-type gates.

We consider IQP-QCBMs defined by an interaction graph \(G=(V,E)\), with one qubit per vertex. The diagonal unitary contains one parameterized \(R_z\) rotation per vertex and one \(R_{zz}\) rotation for every edge,
\begin{equation}
\begin{aligned}D_G(\boldsymbol{\theta}) &= \left[\prod_{(i,j)\in E}R_{zz}^{(i,j)}(2\theta_{ij})\right] \left[\prod_{i\in V}R_z^{(i)}(2\theta_i)\right] \\ &= \exp\!\Big(-i\sum_{(i,j)\in E}\theta_{ij} Z_iZ_j - i\sum_{i\in V}\theta_i Z_i\Big),\end{aligned}
\end{equation}
Experiments use three interaction graphs of increasing sparsity: a fully connected graph, a two-dimensional grid matching the square-lattice connectivity of the IQM Crystal architecture used in our hardware experiments, and a heavy-hex graph matching the layout of IBM heavy-hex processors. Details of these graph constructions are provided in Section~\ref{sec:setup}.

For any interaction graph \(G\), the circuit contains one trainable parameter per vertex and per edge, giving \(n+|E|\) parameters in total.

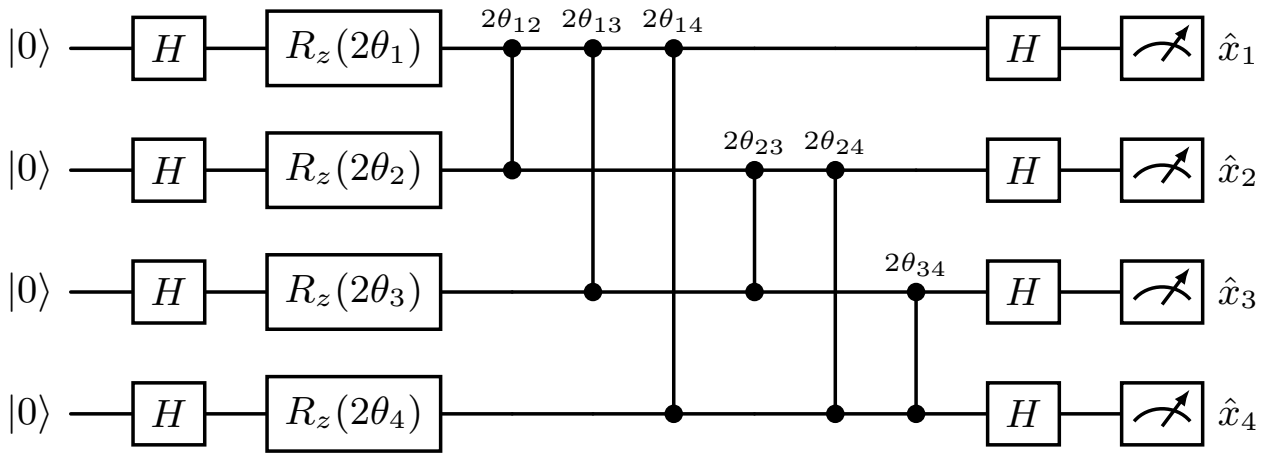
\begin{figure}[t] \centering \resizebox{\columnwidth}{!}{
\begin{quantikz}[ column sep=0.50cm, row sep=0.38cm ] \lstick{$\ket{0}$} & \gate{H} & \gate{R_z(2\theta_1)} & \ctrl[wire style={"2\theta_{12}"{pos=0,anchor=south,yshift=3pt}}]{1} & \ctrl[wire style={"2\theta_{13}"{pos=0,anchor=south,yshift=3pt}}]{2} & \ctrl[wire style={"2\theta_{14}"{pos=0,anchor=south,yshift=3pt}}]{3} & & & & \gate{H} & \meter{} \rstick{$\hat{x}_1$} \\ \lstick{$\ket{0}$} & \gate{H} & \gate{R_z(2\theta_2)} & \ctrl{0} & & & \ctrl[wire style={"2\theta_{23}"{pos=0,anchor=south,yshift=3pt}}]{1} & \ctrl[wire style={"2\theta_{24}"{pos=0,anchor=south,yshift=3pt}}]{2} & & \gate{H} & \meter{} \rstick{$\hat{x}_2$} \\ \lstick{$\ket{0}$} & \gate{H} & \gate{R_z(2\theta_3)} & & \ctrl{0} & & \ctrl{0} & & \ctrl[wire style={"2\theta_{34}"{pos=0,anchor=south,yshift=3pt}}]{1} & \gate{H} & \meter{} \rstick{$\hat{x}_3$} \\ \lstick{$\ket{0}$} & \gate{H} & \gate{R_z(2\theta_4)} & & & \ctrl{0} & & \ctrl{0} & \ctrl{0} & \gate{H} & \meter{} \rstick{$\hat{x}_4$}
\end{quantikz} }
\caption{ Four-qubit IQP-QCBM with fully connected 2-local interactions. The diagonal layer \(D_{K_4}(\boldsymbol{\theta})\) contains one single-qubit \(R_z(2\theta_i)\) rotation per qubit and one two-qubit \(R_{zz}(2\theta_{ij})\) rotation for every unordered pair \(1\leq i<j\leq4\).
The interaction graph is the complete graph \(K_4\) on four vertices, containing six edges and ten trainable parameters.
}
\label{fig:iqp-circuit}
\end{figure}

Figure~\ref{fig:iqp-circuit} illustrates the fully connected 2-local ansatz for four qubits. The circuit contains one \(R_z\) rotation per qubit and one \(R_{zz}\) rotation for each of the six unordered qubit pairs.

A key property of IQP circuits is that their Pauli-$Z$ moments admit efficient classical estimation through Van den Nest's theorem (see Appendix~\ref{sec:appendix_vdn}). Consequently, circuit parameters can be optimized entirely classically using classically estimable moments and their gradients, while retaining a quantum-native sampling model at inference time.

This classical moment-estimation strategy is implemented in the \texttt{iqpopt} library~\cite{recioarmengol2025iqpopt}.

\subsection{Maximum Mean Discrepancy}
The MMD~\cite{gretton2012kernel} is an integral probability metric defined by a positive-definite kernel $K$. For two distributions $p$ and $q$, the squared MMD is
\begin{equation}
\begin{aligned}
\mathrm{MMD}^2(p,q) ={}& \mathbb{E}_{x,x'\sim p}[K(x,x')] -2\mathbb{E}_{x\sim p,y\sim q}[K(x,y)] \\ &+ \mathbb{E}_{y,y'\sim q}[K(y,y')] .
\end{aligned} \label{eq:mmd_population}
\end{equation}
For characteristic kernels, $\mathrm{MMD}(p,q)=0$ if and only if $p=q$. The base kernel in this work is the Gaussian kernel,
\begin{equation}
K(x,y)=\exp\!\left(-\frac{\|x-y\|^2}{2\sigma^2}\right),
\end{equation} where $x,y\in\{0,1\}^n$ and $\sigma$ is the bandwidth parameter. In the experiments we use an equal-weight mixture of up to three Gaussian kernels with different bandwidths; because $\mathrm{MMD}^2$ is linear in the kernel, the loss is the average of the single-kernel losses. We parametrize each bandwidth by its \emph{bodyness}, the expected Hamming weight $n p_\sigma$ of the sampled Pauli operators (Appendix~\ref{sec:appendix_wh}).

Two properties of squared MMD are central to this work. First, for a shift-invariant kernel on the Boolean hypercube it admits a Walsh--Hadamard decomposition as a weighted sum of squared Pauli-$Z$ moment discrepancies~\cite{rudolphTrainabilityBarriersOpportunities2024,recioarmengol2025iqpopt}. Second, for fixed $p$, the mapping $q \mapsto \mathrm{MMD}^2(p,q)$ is exactly quadratic in the probability masses of $q$. This is explicitly visible in Eq.~\eqref{eq:mmd_population}, where the $q$-dependent components consist of a linear cross-term ($-2\mathbb{E}_{x\sim p,y\sim q}[K(x,y)]$) and a quadratic self-interaction term ($\mathbb{E}_{y,y'\sim q}[K(y,y')]$). This quadratic structure is what enables the exact finite-mixture residual objective derived in Section~\ref{sec:proposal}.

\subsection{Functional Gradient Boosting}

Functional gradient boosting~\cite{friedman2001greedy} builds an ensemble $q_t$ by iteratively adding a new component whose output distribution $m_t$ is fit to the functional gradient of a loss $\mathcal{L}[q]$ with respect to the current distribution $q_{t-1}$. For optimization problems defined on the probability simplex $\mathcal{P}$ of distributions on $\{0,1\}^n$, the functional gradient is a real-valued function $g_{t-1}(x)$ on the hypercube. For squared MMD, $g_{t-1}$ is the witness function (Eq.~\eqref{eq:lmo_witness} in Sec.~\ref{sec:proposal}). The standard optimization step uses the Frank--Wolfe algorithm~\cite{frank1956algorithm}, which linearizes $\mathcal{L}$ around $q_{t-1}$ and solves the Linear Minimization Oracle (LMO):
\begin{equation}
    m_t = \arg\min_{m \in \mathcal{P}} \langle g_{t-1},\, m \rangle = \arg\min_{m \in \mathcal{P}} \mathbb{E}_{x \sim m}[g_{t-1}(x)].
\end{equation}

Because the LMO is linear and the probability simplex is convex, its optimum is attained at a vertex, a point mass on a single bitstring. As we show in Section~\ref{sec:proposal} (Eq.~\eqref{eq:lmo}), this is what pushes first-order boosting toward mode collapse. For the squared MMD loss, this is the Frank--Wolfe view of kernel herding~\cite{bachEquivalenceHerdingConditional}, where the linear oracle selects ``super-samples'' (Dirac deltas) to approximate the target distribution~\cite{welling2009herding,chen2012supersampleskernelherding}. Such point-mass selection is appropriate for numerical quadrature, but not for a continuously parameterized generative model such as a QCBM, which it drives toward a single mode.

As an alternative to first-order linearization, second-order boosting methods such as Newton boosting retain a local quadratic approximation of the loss~\cite{chen_xgboost_2016}. Such methods use curvature information in parameter or prediction space, and the resulting surrogate is generally exact only locally. Our construction is analogous in that it retains the quadratic contribution discarded by the Frank--Wolfe linearization. It is not, however, a Newton update in the circuit parameters: no parameter-space Hessian or Newton direction is required. Instead, the squared MMD is already a quadratic functional of the model distribution, making the finite-mixture residual objective globally exact in distribution space.

\section{Exact Quadratic Functional Boosting for QCBMs}
\label{sec:proposal}
We derive the exact loss for adding a component at a prescribed mixing weight (Section~\ref{sec:second_order}), train IQP components classically from Pauli-$Z$ moments (Section~\ref{sec:pauli}), and refit the mixture weights jointly once all components are trained (Section~\ref{sec:qp}); Algorithm~\ref{alg:boosting} combines these steps.

\subsection{Generative Boosting via Convex Combinations of QCBMs}
\subsubsection{Ensemble Boosting Setup}
Let $p_{\mathrm{data}}$ be the target distribution over the binary strings $\{0,1\}^n$. We maintain an ensemble $q_t$ as a convex mixture of QCBMs:
\begin{equation}
    q_t = (1-\alpha_t)\,q_{t-1} + \alpha_t\,m_t,
    \label{eq:mixture}
\end{equation}
where $m_t$ is the output distribution of the newly trained component at iteration $t$ and $\alpha_t \in (0,1]$ is the mixing weight. By construction, $q_t$ is a valid probability distribution for any choice of $\alpha_t$. By recursively expanding Eq.~\eqref{eq:mixture}, the ensemble can be expressed as a convex combination of all previously trained components:
\begin{equation}
    q_t = \sum_{i=0}^t w_i m_i, \qquad w_i = \alpha_i \prod_{j=i+1}^t (1-\alpha_j),
    \label{eq:mixture-combination}
\end{equation}
for $i < t$, with $w_t = \alpha_t$.
At inference time, each sample comes from a component $m_i$ selected classically with probability $w_i$ and executed on quantum hardware. The weights $w_i$ can be set to the mixture weights as in Eq.~\eqref{eq:mixture-combination} or optimized in a post-hoc fully corrective step~\cite{pmlr-v28-jaggi13}, as described in Section~\ref{sec:qp}.

\subsubsection{First-Order Frank--Wolfe and Mode Collapse}
To see formally why the classical first-order approach fails for QCBMs, consider the standard functional gradient boosting step.
The algorithm linearizes the loss around the current ensemble $q_{t-1}$, as a first-order Taylor expansion in distribution space, and minimizes over the output distribution $m_t$ of the new component~\cite{pmlr-v28-jaggi13}.
The functional gradient of $\mathrm{MMD}^2$ at $q_{t-1}$ is the witness function:
\begin{equation}\label{eq:lmo_witness}
    g_{t-1}(y) = 2\!\left(\mathbb{E}_{y' \sim q_{t-1}}[K(y,y')]
    - \mathbb{E}_{x \sim p_{\mathrm{data}}}[K(x,y)]\right),
\end{equation}
and the LMO selects the component minimizing its inner product with the functional gradient, i.e., its expected value:
\begin{equation}\label{eq:lmo}
m_t = \arg\min_{m \in \mathcal{P}}\; \mathbb{E}_{y \sim m}\!\big[g_{t-1}(y)\big].
\end{equation}
Since this objective is linear in $m$, its minimum over the probability simplex is attained at a vertex; one solution is the Dirac distribution at a minimizer $y^\star \in \arg\min_{y} g_{t-1}(y)$:
\begin{equation}
m^*(y) = \begin{cases}
1 & \text{if } y = y^\star, \\
0 & \text{otherwise.}
\end{cases}
\end{equation}

In a continuously parameterized quantum generative model, this oracle therefore rewards concentrating each weak learner on a minimizer of the witness $g_{t-1}$, a bitstring where the current ensemble $q_{t-1}$ most underweights the target in kernel-smoothed terms, rather than spreading it over the full support of the target.

\subsection{Exact Mixture Minimization}
\label{sec:second_order}
For a fixed target distribution, the squared MMD is a quadratic functional of the model distribution. Consequently, for a prescribed mixing weight, the residual objective can be evaluated exactly in distribution space, without any local approximation, and we can minimize the exact mixture loss over $m_t$ directly.

Let $\alpha_t\in(0,1]$ be a prescribed mixing weight at iteration $t$. The exact loss associated with adding a candidate component $m$ to the current ensemble is
\begin{equation}
\begin{aligned}
\label{eq:exact_mixture_loss}
\mathcal{L}_{\mathrm{exact}}(m) ={}& \mathrm{MMD}^2\!\left( p_{\mathrm{data}}, (1-\alpha_t)q_{t-1}+\alpha_t m \right).
\end{aligned}
\end{equation}

Because squared MMD is quadratic in the model distribution and its cross term is bilinear, we can expand $\mathcal{L}_{\mathrm{exact}}(m)$ by substituting $q_{\mathrm{new}}=(1-\alpha_t)q_{t-1}+\alpha_t m$ into Eq.~\eqref{eq:mmd_population}. This residual objective is equivalent, up to a positive factor and a constant, to a dual-MMD loss with a regularization parameter $\lambda_t\in[0,1)$:
\begin{equation}
\begin{aligned}
\label{eq:dual_mmd}
\mathcal{L}_{\lambda_t}(m) ={}& \mathrm{MMD}^2(m,p_{\mathrm{data}}) -\lambda_t\,\mathrm{MMD}^2(m,q_{t-1}), \\ &\hspace{2cm}\lambda_t\in[0,1).
\end{aligned}
\end{equation}

The first term promotes agreement with the target distribution, whereas the negative second term rewards separation from the current ensemble. As shown below, expanding the objective reveals a positive self-energy contribution for the new component. Importantly, this decomposition is exact rather than a local second-order approximation.
\begin{proposition}[Exact residual decomposition]
\label{prop:equivalence}
For $\alpha_t\in(0,1]$,
\begin{equation}
\begin{aligned}\mathcal{L}_{\mathrm{exact}}(m) ={}& \alpha_t\, \mathcal{L}_{1-\alpha_t}(m) \\ &+ (1-\alpha_t)\,\mathrm{MMD}^2(p_{\mathrm{data}},q_{t-1}).\end{aligned}
\label{eq:exact_residual_decomposition}
\end{equation}
The second term does not depend on $m$ and $\alpha_t>0$, so minimizing the exact mixture loss over $m$ is equivalent to minimizing the dual-MMD objective of Eq.~\eqref{eq:dual_mmd} with $\lambda_t=1-\alpha_t$.
\end{proposition}

The result follows by expanding the exact mixture loss and the dual-MMD objective, then collecting terms. The full derivation is provided in Appendix~\ref{sec:appendix_proof}.

\begin{remark}[Self-energy and concentration]
\label{rem:self_energy}
Expanding the dual-MMD objective gives
\begin{equation}
\begin{aligned}
\mathcal{L}_{\lambda}(m)
={}&(1-\lambda)\mathbb{E}_{y,y'\sim m}[K(y,y')] \\
&+2\mathbb{E}_{y\sim m}\Big[
\lambda\mathbb{E}_{x\sim q_{t-1}}[K(x,y)] \\
&\qquad -\mathbb{E}_{x\sim p_{\mathrm{data}}}[K(x,y)]\Big] \\
&+\mathrm{const.}
\end{aligned}
\end{equation}
The first term is the self-energy contribution, with a positive coefficient
since $1-\lambda=\alpha_t>0$. Within the overall minimization, this term penalizes mass concentration of the new component.
For the Gaussian kernel, $\mathbb{E}_{y,y'\sim m}[K(y,y')]$ is maximized by a Dirac distribution, so minimizing the objective penalizes such collapse (Appendix~\ref{sec:appendix_proof}).
\end{remark}

The objective thus balances three effects: attraction toward $p_{\mathrm{data}}$ maintains fidelity to the target, repulsion from $q_{t-1}$ in the reproducing kernel Hilbert space (RKHS) metric discourages the new component from concentrating mass where $q_{t-1}$ already does, and positive self-energy penalizes excessive concentration within the new component. Together, these three terms provide an objective that removes the structural preference for collapse intrinsic to the first-order oracle.

At $t=0$ there is no prior ensemble, so we set $\alpha_0=1$, equivalently $\lambda_0=0$, and the first component minimizes the ordinary squared MMD.

\subsection{Scalable Classical Training via Pauli Moments}
\label{sec:pauli}
All expectation terms in the dual objective $\mathcal{L}_\lambda$ can be computed from Pauli-$Z$ moments $\langle Z_\omega \rangle_p = \mathbb{E}_{x \sim p}[(-1)^{\omega \cdot x}]$, where $\omega\in\{0,1\}^n$ selects the operator $Z_\omega=\bigotimes_{j} Z_j^{\omega_j}$. On the binary hypercube, any shift-invariant kernel $K(x,y)=f(x\oplus y)$, where $\oplus$ denotes bitwise XOR, can be expanded in Pauli-$Z$ operators with weights given by the Walsh--Hadamard coefficients of $f$ (Appendix~\ref{sec:appendix_wh}).

For an isotropic Gaussian kernel, the Walsh--Hadamard coefficients are strictly positive and, after normalization, define a probability mass function $P_\sigma$ over operators $\omega$~\cite{recioarmengol2025iqpopt}. With the component $m$ parametrized by $\theta$, the dual-MMD loss is, up to a constant independent of $\theta$,
\begin{equation}
\begin{aligned}
\mathcal{L}_\lambda(\theta) = \mathbb{E}_{\omega \sim P_\sigma}\!\big[&
    (1-\lambda)\,\langle Z_\omega \rangle_{m_\theta}^2 \\
    & + 2\,\langle Z_\omega \rangle_{m_\theta}\big(
        \lambda\langle Z_\omega \rangle_{q_{t-1}}
        - \langle Z_\omega \rangle_{p_{\mathrm{data}}}
    \big)\big].
\label{eq:empirical_loss}
\end{aligned}
\end{equation}
During step $t$, the outer expectation is estimated over a batch of
operators $W_t \sim P_\sigma$ that is redrawn at every optimizer iteration. The historical ensemble moments $\langle Z_\omega \rangle_{q_{t-1}}$ are computed as $\sum_{i<t} w_i \langle Z_\omega \rangle_{m_i}$ by evaluating the historical components over the newly sampled batch $W_t$.

For the IQP circuit class, both the moments $\langle Z_\omega \rangle_{m_\theta}$ and their analytical gradients with respect to the circuit parameters $\theta$ admit unbiased classical Monte Carlo estimators via the Van den Nest theorem~\cite{nestSimulatingQuantumComputers2010}, detailed in Appendix~\ref{sec:appendix_vdn}, and can be efficiently evaluated by the \texttt{iqpopt} tool~\cite{recioarmengol2025iqpopt}. The full optimization loop is entirely classical, bypassing circuit sampling.

Evaluating Eq.~\eqref{eq:empirical_loss} with a finite number $S$ of
classical Monte Carlo samples introduces an $\mathcal{O}(1/S)$
statistical bias when squaring the sample-mean moments within the self-energy term,
which is corrected by a second-order U-statistic estimator, detailed in Appendix~\ref{sec:appendix_u_stat}.

Sampling operators directly from $P_\sigma$ can be inefficient when the ensemble's residual error is concentrated in specific operator weight classes. To reduce gradient variance, we optionally use a history-dependent importance sampler $Q_t$ that reweights operator classes by the mean-squared residual of the preceding step. The likelihood-ratio weights $P_\sigma / Q_t$ are normalized by their sum over each operator batch, which gives a consistent self-normalized estimator (see Appendix~\ref{sec:appendix_is}).

The method has two parts with different scope. The exact residual objective of Proposition~\ref{prop:equivalence} holds for the squared MMD with any kernel. Classical training additionally requires a positive-definite shift-invariant kernel whose normalized spectrum can be sampled, and a model whose Pauli-$Z$ moments can be estimated classically, as for IQP circuits (Appendix~\ref{sec:appendix_vdn}).

\subsection{Step-Size Scheduling}
\label{sec:schedule}
By Proposition~\ref{prop:equivalence}, the self-energy coefficient $(1-\lambda_t)$  is tied to the step size $\alpha_t$ via $\lambda_t = 1-\alpha_t$. The mixing weight $\alpha_t$ therefore directly configures the optimization landscape for $m_t$. The step size $\alpha_t$ must be fixed \emph{a priori} before training the new component,  and it defines the balance of attraction and repulsion for that boosting iteration. We therefore use the decaying schedule:
\begin{equation}
    \alpha_t = \min\!\left(1,\, \frac{\gamma}{t + \tau}\right),
    \label{eq:schedule}
\end{equation}
with $\gamma > 0$ and $\tau \geq 0$. For instance, setting $\gamma=2$, $\tau=2$ gives $\alpha_t = 2/(t+2)$, the standard Frank--Wolfe schedule~\cite{frank1956algorithm,pmlr-v28-jaggi13}.

By tuning $\gamma$ and $\tau$, we can control the early step sizes  and therefore the initial repulsion strength, balancing the aggressiveness of the ensemble growth with the stability of the optimization.

\subsection{Fully Corrective Post-Processing}
\label{sec:qp}
Once all $T$ components are trained and fixed,  the mixing weights can be optimized jointly. Optimizing the weights jointly corresponds to the Fully Corrective Frank--Wolfe (FCFW) framework~\cite{pmlr-v28-jaggi13, lacoste-julienGlobalLinearConvergence2015}, which re-optimizes the objective by solving the quadratic program (QP):
\begin{equation}
\begin{aligned}
\vec{w}^* = \arg\min_{\vec{w} \in \Delta_T} \mathrm{MMD}^2\!\left(p_{\mathrm{data}},\,
\sum_{i=0}^{T-1} w_i\, m_i\right),
\label{eq:qp}
\end{aligned}
\end{equation}
where $\Delta_T$ is the probability simplex over the $T$ trained components. Expanding the squared MMD turns Eq.~\eqref{eq:qp} into a standard QP with Gram matrix $G_{ij} = \mathbb{E}_{x\sim m_i, y\sim m_j}[K(x,y)]$ and linear term $b_i = \mathbb{E}_{x\sim m_i, y\sim p_{\mathrm{data}}}[K(x,y)]$. We estimate $G$ and $b$ with the Pauli-moment estimators of Section~\ref{sec:pauli} on a common operator batch, apply the U-statistic correction of Appendix~\ref{sec:appendix_u_stat} to the diagonal of $G$, and solve the QP numerically (Appendix~\ref{sec:appendix_diagnostics}). With this correction the estimated $G$ need not be positive semidefinite; Appendix~\ref{sec:appendix_diagnostics} shows that the solution was nonetheless insensitive to the starting point and to the operator batch. The QP has only $T$ variables; Section~\ref{sec:complexity} gives the cost of building it.

This fully corrective step provides two practical benefits. First, it corrects the mixture weights fixed by the \emph{a priori} schedule.  Because the probability simplex $\Delta_T$ contains the weight vector of every intermediate ensemble $q_t$ as a feasible point, the exact minimizer of Eq.~\eqref{eq:qp} has an MMD loss no larger than that of any intermediate ensemble; with estimated $G$ and $b$ this holds up to estimation error. Second, the optimum can lie on the boundary of the simplex, so the QP can drop components entirely.

\subsection{Algorithm}
Algorithm~\ref{alg:boosting} summarizes the complete exact quadratic boosting procedure. The first component minimizes the squared MMD to the data. Each later component is trained with the dual-MMD loss at the scheduled mixing weight, on operator batches redrawn at every Adam step, and the mixture weights are then updated; after the last component, the fully corrective step optionally refits all weights.

\begin{algorithm}[ht]
\SetAlgoLined
\KwIn{Dataset $\mathcal{D} \sim p_{\mathrm{data}}$, iterations $T$, schedule parameters $\gamma > 0$, $\tau \geq 0$, kernel bandwidths $\sigma$, Adam iterations $K_{\mathrm{iter}}$.} \KwOut{Component distributions $\mathcal{M}$ and mixture weights $\vec{w}$.}

Initialize $\mathcal{M} \leftarrow \emptyset$, weight vector $\vec{w} \leftarrow []$\;

\For{$t = 0$ \KwTo $T-1$}{
    \uIf{$t = 0$}{
        \tcp{Initialization: standard MMD}
        $\alpha_t \leftarrow 1$\;
    }\Else{
        $\alpha_t \leftarrow \min\!\left(1,\, \frac{\gamma}{t+\tau}\right)$\;
    }
    $\lambda_t \leftarrow 1 - \alpha_t$\;

    \For{$k = 1$ \KwTo $K_{\mathrm{iter}}$}{
        Sample operator batch $W_t \sim P_\sigma$, or $W_t \sim Q_t$ with importance sampling\;
        Evaluate $\langle Z_\omega \rangle_{p_{\mathrm{data}}}$ on $W_t$\;
        \uIf{$t > 0$}{
            \tcp{Evaluate historically via \texttt{iqpopt}}
            $\langle Z_\omega \rangle_{q_{t-1}} \leftarrow \sum_{i=0}^{t-1} w_i\,\langle Z_\omega \rangle_{m_i}$ for $\omega \in W_t$\;
        }\Else{
            $\langle Z_\omega \rangle_{q_{t-1}} \leftarrow 0$\;
        }
        Take one Adam step on $\hat{\mathcal{L}}_{\lambda_t}(\theta)$\;
    }
    Set $m_t \leftarrow m_\theta$\;

    $\mathcal{M} \leftarrow \mathcal{M} \cup \{m_t\}$\;

    \tcp{Update running mixture weights}
    \For{$i = 0$ \KwTo $t-1$}{
        $w_i \leftarrow (1 - \alpha_t) w_i$\;
    }
    Append $w_t \leftarrow \alpha_t$ to $\vec{w}$\;
}

\uIf{Fully corrective post-processing}{
    Solve QP~\eqref{eq:qp} for weights $\vec{w}^* \in \Delta_T$\;
    $\vec{w} \leftarrow \vec{w}^*$\;
}

\Return $\mathcal{M}$ and $\vec{w}$\;
\caption{Exact Quadratic Functional Boosting for QCBMs}
\label{alg:boosting}
\end{algorithm}

\subsection{Computational Complexity}
\label{sec:complexity}
We analyze the classical training complexity of Algorithm~\ref{alg:boosting} in terms of qubit count $n$, parameter count $N_\theta$, ensemble size $T$, inner optimization steps $K_{\text{iter}}$, operator batch size $L$, dataset size $N$, and estimation precision $\epsilon$.

Training each component $t \in \{0, \dots, T-1\}$ requires $K_{\text{iter}}$ gradient descent steps. In each step, computing the active component's Pauli-$Z$ expectations and gradients costs $\mathcal{O}(N_\theta(n+L)/\epsilon^2)$ operations. To prevent bias from cached empirical samples, the ensemble expectation over the $t$ historical components is dynamically re-evaluated on each fresh operator batch $W_t$, adding an $\mathcal{O}(t N_\theta (n+L) / \epsilon^2)$ overhead per step. Summing over $T$ boosting stages and $K_{\text{iter}}$ inner iterations, the total simulation cost for model circuit expectations is $\mathcal{O}(K_{\text{iter}} T^2 N_\theta (n+L)/\epsilon^2)$.

Additionally, evaluating empirical target moments for each fresh operator batch $W_t$ over $N$ dataset samples requires $\mathcal{O}(L n N)$ operations per gradient step, totaling $\mathcal{O}(K_{\text{iter}} T L n N)$ across all $T$ components. Even for the fully connected 2-local IQP ansatz, $N_\theta = \mathcal{O}(n^2)$, ensuring the classical training runtime remains strictly polynomial in all parameters. Finally, the optional FCFW post-processing evaluates the $T$ components on a common operator batch at cost $\mathcal{O}(T N_\theta (n+L)/\epsilon^2)$, builds the $T\times T$ Gram matrix in $\mathcal{O}(T^2 L)$ and solves a quadratic program in $T$ variables; this cost is negligible for the small ensemble sizes ($T \le 10$) used in practice.

Thus, the overall classical training complexity is
\begin{equation}
\mathcal{O}\Big(K_{\text{iter}} T^2 N_\theta (n+L)/\epsilon^2 + K_{\text{iter}} T L n N + T^2 L\Big),
\end{equation}
which is polynomial in the qubit count $n$, parameter count $N_\theta$, ensemble size $T$, operator batch size $L$, dataset size $N$, and inverse precision $1/\epsilon$.

\section{Experiments}
\label{sec:experiments}

We test the framework in four experiments. Sections~\ref{sec:setup}--\ref{sec:hpo} describe the implementation, the target distributions and the hyperparameter optimization. Section~\ref{sec:results} compares boosted ensembles with compute-matched single circuits on $20$-qubit benchmarks, where the exact TVD can be computed, and follows how the gain changes from $12$ to $28$ qubits. Section~\ref{sec:ablation} replaces the exact residual objective with two alternatives, and Section~\ref{sec:qpu_execution} samples the trained ensembles on a quantum processor at $20$ and $54$ qubits.

\subsection{Experimental Setup and Implementation}
\label{sec:setup}
The exact mixture minimization requires tracking the running ensemble and evaluating the dual-MMD objective (Eq.~\eqref{eq:empirical_loss}) iteratively. We implemented it on top of the \texttt{iqpopt} library~\cite{recioarmengol2025iqpopt}, extended to re-evaluate past components so that the self-energy and repulsion terms and their gradients are estimated classically (Section~\ref{sec:pauli} and Appendix~\ref{sec:appendix_u_stat}). The inner parameter optimization for each component is performed using the Adam optimizer~\cite{kingmaAdamMethodStochastic2017}.

For the weak learners in our ensemble, we employ 2-local IQP circuit ansatzes, an example of which is illustrated in Figure~\ref{fig:iqp-circuit}. The diagonal unitary $D(\theta)$ consists of a single layer of parameterized single-qubit $Z$ rotations and two-qubit $ZZ$ rotations applied according to a specified interaction graph. We evaluate three different interaction graphs: a heavy-hex graph, a 2D grid, and a fully connected graph. The heavy-hex and 2D grid topologies are chosen to reflect the native connectivity of current superconducting quantum hardware, while the fully connected graph serves as a theoretical upper bound on expressivity for second-order interactions, featuring all-to-all pairwise connectivity. The total number of trainable parameters, $N_\theta$, scales with the number of qubits $n$ and the connectivity of the graph. Except for the scaling study (Fig.~\ref{fig:scaling}), the simulations use 20-qubit systems, which allow exact classical evaluation of the full probability distribution. The heavy-hex graph is the subgraph of the coupling map of the 156-qubit IBM Aachen processor induced by its first $n$ qubits, so the circuit uses only couplings available on that processor; for $n=20$ it is a $16$-qubit chain with four pendant qubits. For the heavy-hex topology, this results in $N_\theta = 39$; for the 2D grid ($5\times 4$), $N_\theta = 51$; and for the fully connected graph, $N_\theta = 210$.

Performance is evaluated using MMD alongside the Total Variation Distance (TVD). Evaluating TVD at scale is difficult. The exact value requires summing over the entire $2^n$ state space, which becomes classically intractable for large $n$. Estimating TVD from a limited number of samples is noisy and statistically biased because the state space is too vast to cover adequately.

We therefore report exact TVD for the tractable 20-qubit experiments and use Hamming-distance and mode-coverage diagnostics (sample allocation fractions) for larger-scale and hardware experiments. These measures are tailored to the target distributions described below and remain meaningful without enumerating the full state space.

\subsection{Target Distributions}
We evaluate the boosting framework on two synthetic discrete target distributions $p_{\mathrm{data}}$ defined on the hypercube $\{0,1\}^n$.

The first is a controlled Bernoulli mixture that isolates the core boosting mechanism and scales to large qubit counts. The second is a Hopfield Boltzmann distribution with a non-trivial correlation structure and tunable landscape complexity.

\subsubsection{Bernoulli mixture on the hypercube}
The first target is an $R$-component mixture of product-Bernoulli distributions on $\{0,1\}^n$. Each component $r$ is centered at a binary pattern $c_r \in \{0,1\}^n$ with a symmetric flip rate $p \in (0,1)$ per bit. The target density is
\begin{equation}
\begin{aligned}
    p(x) &= \frac{1}{R} \sum_{r=1}^{R} p^{\,d_H(x, c_r)} (1-p)^{n - d_H(x, c_r)},
    \label{eq:bernoulli_mixture}
\end{aligned}
\end{equation}
where $d_H(x,c_r)$ is the Hamming distance between $x$ and $c_r$.

This model is the discrete analogue of an isotropic Gaussian mixture on the hypercube: the total probability mass at exact Hamming distance $\rho$ from a center $c_r$ follows the binomial distribution $\binom{n}{\rho} p^{\rho}(1-p)^{n-\rho}$. Sampling proceeds by drawing a component index $r \sim \mathrm{Uniform}\{1,\dots,R\}$ and flipping each bit of $c_r$ independently with probability $p$. The number of modes $R$ controls the number of distinct peaks, while $p$ controls their sharpness: small $p$ produces $R$ well-separated modes, and $p \to \tfrac12$ collapses the mixture toward the uniform distribution.

Because the true density is available in closed form (Eq.~\eqref{eq:bernoulli_mixture}), this target supports exact likelihood evaluation at qubit counts where exhaustive enumeration of the $2^n$ state space is intractable. We assess generative performance by comparing the Hamming-distance histogram of samples from the learned model against the ground-truth binomial profile, providing a scalable diagnostic as $n$ grows.

\subsubsection{Hopfield Boltzmann Distribution}

The second target introduces correlated interactions absent from the independent-bit Bernoulli mixture. Its multimodal landscape is physically motivated, and its complexity is controlled by two well-understood parameters.

We sample $P$ binary patterns $\xi^{\mu} \in \{-1,+1\}^n$ uniformly at random and embed them as stable attractors via the Hebbian coupling matrix
\begin{equation}
    J_{ij} = \frac{1}{n} \sum_{\mu=1}^{P} \xi^{\mu}_i \xi^{\mu}_j, \quad
    J_{ii} = 0 .
    \label{eq:hebbian_rule}
\end{equation}
For a spin configuration $s \in \{-1,+1\}^n$, the energy is
$E(s) = -\sum_{i<j} J_{ij} s_i s_j$, and the target distribution is the Boltzmann density at inverse temperature $\beta > 0$:
\begin{equation}
    p(s) = \frac{e^{-\beta E(s)}}{Z(\beta)}, \qquad Z(\beta)=\sum_{s}e^{-\beta E(s)} .
    \label{eq:hopfield_boltzmann}
\end{equation}

Two parameters govern the learning difficulty of this target distribution. For the tested $P \le 2$, the energy minima are the $2P$ stored patterns $\{\pm\xi^\mu\}$, so $P$ sets the number of modes, and the inverse temperature $\beta$ controls their sharpness. High $\beta$ freezes the target patterns into isolated spikes that are difficult for an optimizer to discover, whereas low $\beta$ smooths the energy landscape and broadens the target support, making the distribution fundamentally easier to navigate.

For the Hopfield experiments ($n = 20$), the full $2^n$ state space can be enumerated, giving exact access to $Z(\beta)$ and per-configuration likelihoods. This target thus serves as a controlled stress test for the boosting framework's ability to capture correlated multimodality, complementing the independent-bit structure of the Bernoulli mixture.

To complement exact state-space metrics, we also measure how well the model learns the overall energy profile of the target. Any state-space distribution $p$ induces a probability distribution over discrete energy levels, $p_E(e) = \sum_{s: E(s)=e} p(s)$. We then compute the TVD between the target and model energy distributions, denoted $\text{TVD}_{\text{energy}}$. While exact state-space TVD checks whether individual bitstrings match, $\text{TVD}_{\text{energy}}$ measures how well the model captures the overall distribution of energy levels.

\begin{figure*}[htbp]
    \centering
    \includegraphics[width=\textwidth]{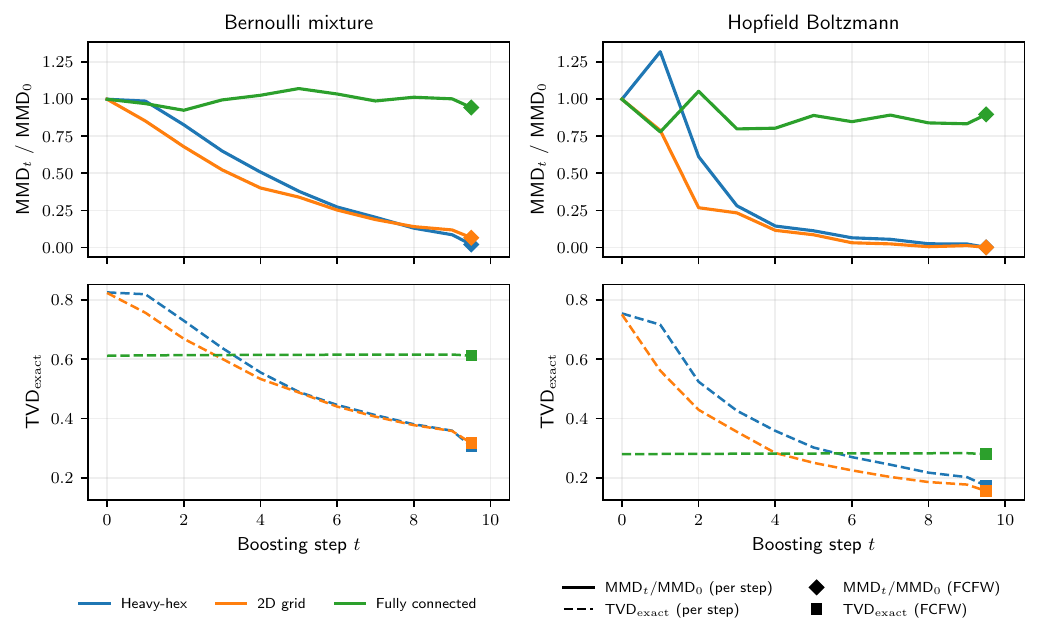}
    \caption{Average metrics progression in the boosting steps. Top: mean relative MMD loss, the ratio of the loss at step $t$ to the initial loss (solid lines). Bottom: mean exact TVD at each boosting step (dashed lines). Each color represents a different ansatz topology. Lines show mean values over all dataset variations and $5$ independent retrainings with different seeds. The left panel shows the Bernoulli-mixture targets, and the right panel shows the Hopfield targets. Final markers indicate the values after the FCFW post-processing step. For each configuration, the MMD at step $t$ and at step $0$ are averaged over seeds and clamped to a minimum of $10^{-6}$, because the U-statistic estimate can be negative, before taking their ratio; the ratios are then averaged over dataset variations.}
    \label{fig:hpo_progression}
\end{figure*}

\begin{figure*}[htbp]
    \centering
    \includegraphics[width=\textwidth]{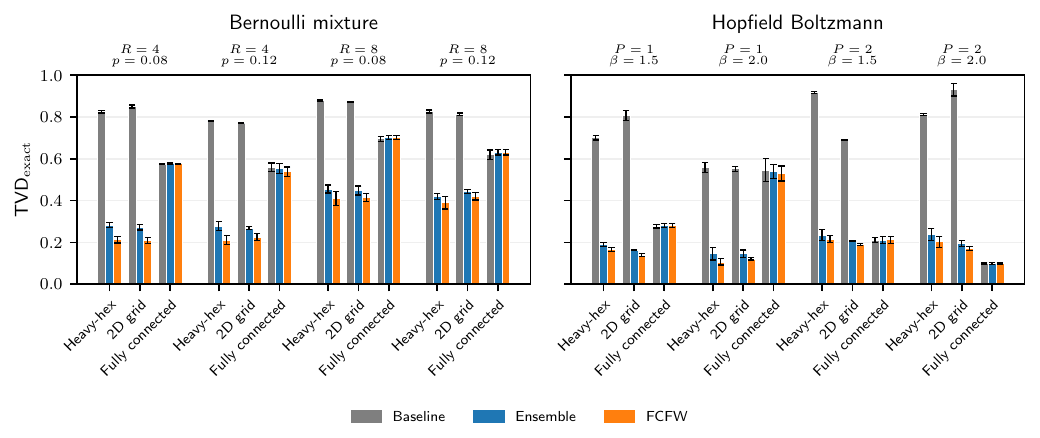}
    \caption{Exact TVD of the Baseline, Ensemble and FCFW models for the configuration selected by each HPO study, for each dataset variation and ansatz topology. Each bar is the mean over $5$ independent retrainings with different seeds, which redraw the training samples and the initialization for a fixed target; error bars indicate one standard deviation. The left panel shows the Bernoulli-mixture targets, and the right panel shows the Hopfield targets.}
    \label{fig:hpo_tvd_bar}
\end{figure*}

\subsection{Hyperparameter Optimization}
\label{sec:hpo}

We performed hyperparameter optimization (HPO) independently for every target-distribution configuration and circuit topology. All HPO studies used $n=20$ qubits and the three topologies of Section~\ref{sec:setup}. For the Bernoulli-mixture targets we considered the four combinations
\begin{equation}
    (R,p)\in\{(4,0.08),(4,0.12),(8,0.08),(8,0.12)\}.
\end{equation}
For the Hopfield targets, we considered
\begin{equation}
    (P,\beta)\in\{(1,1.5),(1,2.0),(2,1.5),(2,2.0)\}.
\end{equation}
The Cartesian product of the three topologies and four configurations for each of the two target families resulted in $24$ independent optimization studies.

Each study used the Gaussian-process expected-improvement sampler of Optuna~\cite{irieBatchAcquisitionFunction2025, akibaOptunaNextgenerationHyperparameter2019} with a budget of $160$ trials.

Table~\ref{tab:hpo_settings} in Appendix~\ref{sec:additional_results} summarizes the fixed settings and search space used in every study.

The optimization objective was the exact TVD between the sequentially weighted ensemble and the target,
\begin{equation}
\operatorname{TVD}_{\mathrm{exact}}(p,q) = \frac{1}{2}\sum_{x\in\{0,1\}^{n}} \left|p(x)-q(x)\right|.
\label{eq:tvd_exact_hpo}
\end{equation}

All trials used an ensemble of $10$ IQP-QCBMs trained for $512$ Adam iterations each. The compute-matched standalone baseline was trained for the same total of $5120$ iterations at the learning rate selected for the ensemble. Both the standalone baseline and the first ensemble component ($m_0$) were initialized according to the covariance initialization strategy of \texttt{iqpopt}~\cite{recio-armengolTrainClassicalDeploy2026}, which has been shown to improve the optimization landscape compared to full-angle random initialization~\cite{lerch_iqp_2026}. Subsequent ensemble components ($m_t$ for $t \ge 1$) were initialized randomly.

After each study ended, we retained the configuration with minimum exact TVD. To assess whether the selected result was robust to random initialization and dataset sampling, the winning configuration was retrained using five independent seeds. We report the mean and standard deviation over these retrainings for the standalone baseline, the sequentially weighted ensemble, and the ensemble after fully corrective weight optimization. Hyperparameters were selected exclusively from the original HPO runs; the five-seed retrainings were used only for stability analysis and final reporting.

\subsection{Tractable Experiments}
\label{sec:results}

We first present the results for 20-qubit experiments, a scale compatible with exact circuit simulation. We evaluated the Bernoulli-mixture and Hopfield datasets, using four configurations for each of them. Hyperparameters were optimized as described in Section~\ref{sec:hpo}.

Figure~\ref{fig:hpo_progression} shows the progression of the relative MMD loss and the exact TVD at each boosting step, averaged over all dataset variations and retraining seeds. The TVD is computed exactly, as described in Eq.~\eqref{eq:tvd_exact_hpo}.

The left panel displays the Bernoulli-mixture targets. Here, the ensemble shows a steady decreasing trend in both metrics for the sparser heavy-hex and grid topologies. In contrast, the fully connected topology fails to improve over the single QCBM baseline. For the sparser topologies, the TVD is still decreasing at the final step, suggesting potential for further improvement with additional boosting iterations, or a more aggressive step-size schedule. The fully corrective (FCFW) post-processing step consistently provides an additional performance increase.

The right panel shows a similar trend for the Hopfield targets: after an initial MMD increase for heavy-hex, boosting improves the heavy-hex and grid topologies but not the fully connected one. For the $P=2$ Hopfield targets, the first fully connected component is already within the finite-dataset sampling noise, and the U-statistic estimate of the training MMD is near zero or slightly negative (Table~\ref{tab:hpo_hopfield}). Computed exactly, the squared MMD between the first fully connected component and the target is $0.5$--$2$ times the standard deviation of the squared MMD between the target and a fresh training set of the same size (Appendix~\ref{sec:appendix_diagnostics}). On the other targets the first fully connected component lies $9$--$140$ such standard deviations from the target, so finite-dataset sampling noise alone does not explain why boosting stalls there. By contrast, after the fully corrective step the heavy-hex and grid ensembles reach $0.6$--$7.3$ standard deviations on the Hopfield targets.

On average, the sparser topologies begin with a higher initial loss but improve steadily under boosting, whereas the fully connected topology starts with a better single model and then stalls. Section~\ref{sec:discussion} discusses a possible cause.

The final TVD values of all three models are summarized in Figure~\ref{fig:hpo_tvd_bar}, with full numerical data provided in Appendix~\ref{sec:additional_results}. Across all dataset variations, after the FCFW step both sparse topologies lower the mean exact TVD relative to the single QCBM baseline on all eight targets, while for the fully connected topology the changes are small and of mixed sign. The FCFW step lowers TVD relative to the sequential ensemble in all but one configuration. Among the tested circuit topologies, the heavy-hex and grid topologies perform very similarly and yield the best overall performance in the majority of tasks.

Among the Bernoulli-mixture targets, as expected, the $R=4$ cases are easier to learn than the $R=8$ cases, while the $p$ parameter, which just widens the target modes, has a milder effect on task difficulty.

For the Hopfield targets, performance strongly depends on the chosen topology. With the sparser heavy-hex and grid circuits, the final error increases as more patterns ($P$) are added. For both sparse topologies, the $P=1$, $\beta=2.0$ target ends with the lowest Hopfield TVD (Table~\ref{tab:hpo_hopfield}).

The fully connected topology behaves differently. It performs poorly on the simpler $P=1$ targets, but delivers the best absolute performance on the more complex target ($P=2$, $\beta=2.0$). This suggests that its all-to-all connectivity, although it hinders sequential boosting, better matches the correlations of the more complex target. For both $P=2$ targets, the squared MMD of the first component is already comparable to the finite-dataset sampling noise (Appendix~\ref{sec:appendix_diagnostics}), although the exact TVD of the fully connected models remains about $0.21$ ($\beta=1.5$) and $0.10$ ($\beta=2.0$). In all other scenarios, the sparser heavy-hex and grid topologies give the best overall performance.

\begin{figure}[!htbp]
    \centering
    \includegraphics[width=\columnwidth]{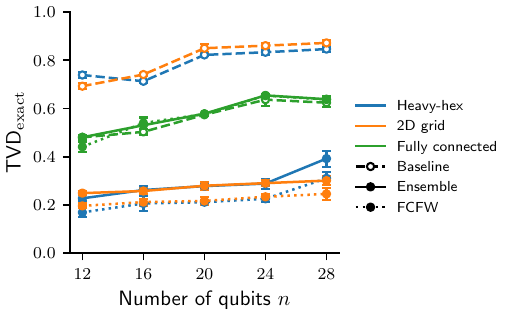}
    \caption{Exact TVD against the number of qubits for the Bernoulli mixture with $R=4$, $p=0.08$, using for each topology the hyperparameters selected at $20$ qubits. Color marks the topology; dashed lines with open markers show the compute-matched single circuit (Baseline), solid lines the sequentially weighted ensemble and dotted lines the fully corrective ensemble (FCFW). Points are means over five seeds, and error bars show one standard deviation.}
    \label{fig:scaling}
\end{figure}

To test how the gain changes with size, we retrained the Bernoulli mixture with $R=4$, $p=0.08$ at $12$ to $28$ qubits, reusing for each topology the hyperparameters selected at $20$ qubits (Fig.~\ref{fig:scaling}). The compute-matched single circuit degraded with size on both sparse topologies, from an exact TVD of $0.69$ to $0.87$ on the 2D grid. On the 2D grid, the fully corrective ensemble stayed between $0.20$ and $0.25$ up to $28$ qubits. The heavy-hex ensemble matched it up to $24$ qubits and degraded at $28$ qubits, the first size at which its graph contains cycles. The fully connected ensemble did not improve on its single circuit at any size.

\subsection{Ablation of the residual objective}
\label{sec:ablation}
To test whether the exact residual objective is responsible for these gains, we retrained the selected configuration of each heavy-hex and 2D-grid study with three choices of the loss weight $\lambda_t$, keeping the mixing weights $\alpha_t$, all other hyperparameters, the seeds and the fully corrective step unchanged: the exact residual $\lambda_t = 1-\alpha_t$ of Proposition~\ref{prop:equivalence}; $\lambda_t = 0$, which trains every component on the data alone; and $\lambda_t = 1$, the first-order Frank--Wolfe objective, which drops the self-energy term. In all three variants the first component is trained on the data alone. With $\lambda_t=1$ the components remain IQP circuits trained by gradient descent, so this variant tests the linearized objective rather than an exact linear minimization oracle. Table~\ref{tab:ablation} reports the exact TVD of the fully corrective ensembles. The exact residual gave the lowest TVD on all $16$ configurations and in all $80$ paired seeds against both alternatives, with mean margins between $0.17$ and $0.62$. Retraining with the exact residual reproduced the mean FCFW TVD of Tables~\ref{tab:hpo_hamming} and~\ref{tab:hpo_hopfield} to within $0.018$ on every configuration.

The two alternatives fail in different ways. On the Bernoulli mixture with $R=4$, $p=0.08$ (2D grid), the sequential ensemble trained with $\lambda_t=0$ stayed at a TVD of about $0.84$ over all ten components, and its fully corrective ensemble assigned $4\%$ of its probability to the least covered center and $43\%$ to the most covered one; the components repeatedly fit the same modes. With $\lambda_t=1$ the TVD fell over the first three or four components and then stalled near $0.75$, and the mean Hamming distance to the nearest center was $3.24$, against $1.73$ with the exact residual (means over five seeds).

\begin{table*}[t]
\centering
\caption{Ablation of the residual objective. Exact TVD of the fully corrective ensemble (mean $\pm$ standard deviation over $5$ seeds) when each component is trained with the exact residual $\lambda_t = 1-\alpha_t$, with $\lambda_t = 0$ (data only) or with $\lambda_t = 1$ (first-order objective). All other settings follow the selected configuration of each study. Bold marks the lowest mean; the last column counts the seeds in which the exact residual gave a lower TVD than both alternatives.}
\label{tab:ablation}
\small
\begin{tabular}{lllcccc}
\toprule
Target & Setting & Topology & $\lambda_t = 1-\alpha_t$ & $\lambda_t = 0$ & $\lambda_t = 1$ & Wins \\
\midrule
Bernoulli & $R=4$, $p=0.08$ & 2D grid & \textbf{0.209 $\pm$ 0.030} & 0.831 $\pm$ 0.021 & 0.699 $\pm$ 0.010 & 5/5 \\
Bernoulli & $R=4$, $p=0.08$ & heavy-hex & \textbf{0.217 $\pm$ 0.027} & 0.805 $\pm$ 0.014 & 0.689 $\pm$ 0.004 & 5/5 \\
Bernoulli & $R=4$, $p=0.12$ & 2D grid & \textbf{0.216 $\pm$ 0.010} & 0.762 $\pm$ 0.013 & 0.735 $\pm$ 0.008 & 5/5 \\
Bernoulli & $R=4$, $p=0.12$ & heavy-hex & \textbf{0.219 $\pm$ 0.011} & 0.757 $\pm$ 0.026 & 0.741 $\pm$ 0.009 & 5/5 \\
Bernoulli & $R=8$, $p=0.08$ & 2D grid & \textbf{0.405 $\pm$ 0.012} & 0.858 $\pm$ 0.015 & 0.718 $\pm$ 0.005 & 5/5 \\
Bernoulli & $R=8$, $p=0.08$ & heavy-hex & \textbf{0.417 $\pm$ 0.038} & 0.871 $\pm$ 0.004 & 0.717 $\pm$ 0.003 & 5/5 \\
Bernoulli & $R=8$, $p=0.12$ & 2D grid & \textbf{0.421 $\pm$ 0.021} & 0.804 $\pm$ 0.011 & 0.779 $\pm$ 0.012 & 5/5 \\
Bernoulli & $R=8$, $p=0.12$ & heavy-hex & \textbf{0.408 $\pm$ 0.022} & 0.792 $\pm$ 0.011 & 0.778 $\pm$ 0.012 & 5/5 \\
Hopfield & $P=1$, $\beta=1.5$ & 2D grid & \textbf{0.138 $\pm$ 0.014} & 0.542 $\pm$ 0.171 & 0.605 $\pm$ 0.014 & 5/5 \\
Hopfield & $P=1$, $\beta=1.5$ & heavy-hex & \textbf{0.163 $\pm$ 0.014} & 0.452 $\pm$ 0.176 & 0.588 $\pm$ 0.010 & 5/5 \\
Hopfield & $P=1$, $\beta=2.0$ & 2D grid & \textbf{0.122 $\pm$ 0.008} & 0.385 $\pm$ 0.196 & 0.291 $\pm$ 0.014 & 5/5 \\
Hopfield & $P=1$, $\beta=2.0$ & heavy-hex & \textbf{0.106 $\pm$ 0.017} & 0.502 $\pm$ 0.016 & 0.297 $\pm$ 0.008 & 5/5 \\
Hopfield & $P=2$, $\beta=1.5$ & 2D grid & \textbf{0.207 $\pm$ 0.020} & 0.606 $\pm$ 0.066 & 0.599 $\pm$ 0.013 & 5/5 \\
Hopfield & $P=2$, $\beta=1.5$ & heavy-hex & \textbf{0.211 $\pm$ 0.024} & 0.643 $\pm$ 0.136 & 0.813 $\pm$ 0.003 & 5/5 \\
Hopfield & $P=2$, $\beta=2.0$ & 2D grid & \textbf{0.174 $\pm$ 0.014} & 0.660 $\pm$ 0.143 & 0.552 $\pm$ 0.016 & 5/5 \\
Hopfield & $P=2$, $\beta=2.0$ & heavy-hex & \textbf{0.191 $\pm$ 0.019} & 0.627 $\pm$ 0.088 & 0.487 $\pm$ 0.006 & 5/5 \\
\bottomrule
\end{tabular}
\end{table*}

\begin{table*}[t]
\centering
\caption{Hamming distance metrics for the Bernoulli-mixture targets. The mean Hamming distance ($\mu_{d_H}$), minimum and maximum fractions of samples assigned to any single center ($f_{\min}$ and $f_{\max}$), and TVD between the target and model Hamming-distance histograms ($\text{TVD}_{d_H}$) are reported for a finite sample drawn from the target (GT), the first ensemble component on its own (Baseline; $512$ Adam iterations, not the compute-matched baseline of Tables~\ref{tab:hpo_hamming} and~\ref{tab:hpo_hopfield}), the sequentially weighted ensemble (Ensemble), and the fully corrective ensemble (FCFW), sampled on the noiseless simulator (SIM) or the IQM Emerald QPU (QPU). Ensemble and FCFW rows draw samples from the component shots in proportion to the weights, and the $20$-qubit Baseline rows subsample $1000$ of the $1024$ shots; entries are mean $\pm$ standard deviation over $50$ resampling seeds, and single values do not vary at three decimals. Circuits were transpiled with Qiskit at optimization level 1.}
\label{tab:hamming_distance_metrics}
\begin{tabular}{llccccc}
\toprule
Data & Model & Backend & $\mu_{d_H}$ & $f_{\min}$ & $f_{\max}$ & TVD$_{d_H}$ \\
\midrule
20q & GT & - & 1.641 & 0.231 & 0.271 & - \\
20q & Baseline & SIM & 5.002 $\pm$ 0.009 & 0.019 $\pm$ 0.001 & 0.630 $\pm$ 0.003 & 0.703 $\pm$ 0.002 \\
20q & Baseline & QPU & 5.401 $\pm$ 0.008 & 0.036 $\pm$ 0.001 & 0.610 $\pm$ 0.003 & 0.764 $\pm$ 0.002 \\
20q & Ensemble & SIM & 2.297 $\pm$ 0.042 & 0.211 $\pm$ 0.004 & 0.288 $\pm$ 0.003 & 0.155 $\pm$ 0.010 \\
20q & Ensemble & QPU & 3.418 $\pm$ 0.051 & 0.209 $\pm$ 0.004 & 0.290 $\pm$ 0.004 & 0.425 $\pm$ 0.016 \\
20q & FCFW & SIM & 1.766 $\pm$ 0.036 & 0.229 $\pm$ 0.003 & 0.263 $\pm$ 0.002 & 0.061 $\pm$ 0.014 \\
20q & FCFW & QPU & 2.994 $\pm$ 0.056 & 0.224 $\pm$ 0.003 & 0.266 $\pm$ 0.003 & 0.360 $\pm$ 0.016 \\
\midrule
54q & GT & - & 4.282 & 0.246 & 0.254 & - \\
54q & Baseline & QPU & 19.532 & 0.166 & 0.323 & 0.998 \\
54q & Ensemble & QPU & 12.017 $\pm$ 0.073 & 0.213 $\pm$ 0.004 & 0.297 $\pm$ 0.003 & 0.779 $\pm$ 0.007 \\
54q & FCFW & QPU & 10.564 $\pm$ 0.087 & 0.231 $\pm$ 0.002 & 0.267 $\pm$ 0.003 & 0.754 $\pm$ 0.008 \\
\bottomrule
\end{tabular}
\end{table*}

\subsection{QPU execution}
\label{sec:qpu_execution}
To test the framework under realistic hardware noise, we executed the trained ensembles on the IQM Emerald superconducting quantum processor~\cite{iqm_emerald}, a 54-qubit quantum processing unit (QPU) based on the Crystal 54 architecture. We transpiled each component with Qiskit, ran it without error mitigation and collected $1024$ shots. To build the final generated distribution, we drew $N$ samples in total, $\lfloor w_i N \rfloor$ from component $i$ without replacement, assigning the remaining samples to the components with the largest weights; $N$ equals the training-set size ($1000$ at $20$ qubits, $1600$ at $54$ qubits). In both experiments the Baseline is the first ensemble component on its own, trained for $512$ Adam iterations; its histogram uses $1000$ of its shots at $20$ qubits and all $1024$ at $54$ qubits. At $20$ qubits we also compared the QPU results against a noiseless Qiskit Aer simulation of the same transpiled circuits with the same shot counts; at both sizes we also compared them against samples from the ground-truth distributions.

\subsubsection{Tractable Verification}
The first hardware experiment was performed on the 20-qubit Bernoulli-mixture target, specifically the $R=4, p=0.08$ case, at a scale compatible with classical simulation. This serves as a direct baseline to isolate the impact of QPU noise. Following Sections~\ref{sec:setup} and~\ref{sec:hpo}, we used the 2D grid topology and hyperparameters found via HPO. We compared the QPU execution against both the classical simulation of the exact same ensemble and a finite sample from the target distribution (GT).

\begin{figure}[htbp]
    \centering
    \includegraphics[width=\columnwidth]{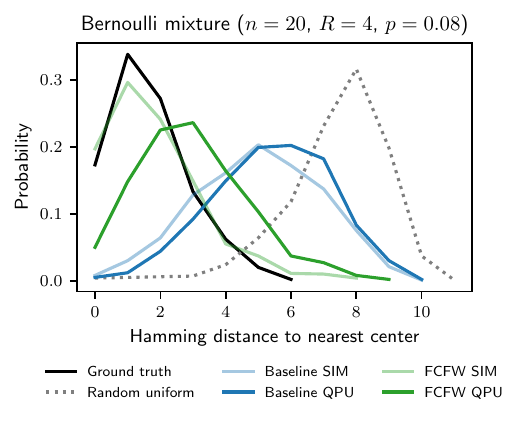}
    \caption{Distribution of the Hamming distance from each sample to its nearest center for the Bernoulli-mixture target with $20$ qubits, $R=4$ and $p=0.08$: ground truth, and the single QCBM baseline and FCFW ensemble on the simulator (SIM) and the QPU. The dotted line shows the uniform distribution for reference.}
    \label{fig:hamming_20q_histogram}
\end{figure}

Figure~\ref{fig:hamming_20q_histogram} shows the resulting Hamming distance distributions. As expected, hardware noise degrades the absolute performance for all models compared to the simulator. However, the fully corrective (FCFW) ensemble maintains a clear advantage over the single QCBM baseline, providing the closest match to the ground truth.

The boosting framework also prevents the severe mode collapse of the first component alone. As detailed in Table~\ref{tab:hamming_distance_metrics}, the four target modes have equal weight, so we compare the fraction of samples whose nearest center is each $c_r$ (ties go to the lowest index) with the same fractions in the target sample ($f_{\min} = 0.231$, $f_{\max} = 0.271$). On the simulator, the Baseline severely collapsed, assigning 63\% of its samples to one mode ($f_{\max} = 0.630$) while leaving another virtually empty ($f_{\min} = 0.019$). The FCFW ensemble, however, achieved balanced coverage ($f_{\min} = 0.229$, $f_{\max} = 0.263$) and kept this balance under QPU noise.

\subsubsection{Scale Test at 54 Qubits}
To test the framework beyond the size at which the full output distribution can be enumerated, we extended the Bernoulli-mixture target to 54 qubits. For this task, we placed the $ZZ$ interactions on the native connectivity graph of the 54 QPU qubits. We did not run the hyperparameter optimization at this size, and trained $T=10$ components on $1600$ data samples with fixed kernel bandwidths $\sigma\in\{0.5,1.0,2.0\}$ and the settings in Table~\ref{tab:hpo_settings}.

\begin{figure}[htbp]
    \centering
    \includegraphics[width=\columnwidth]{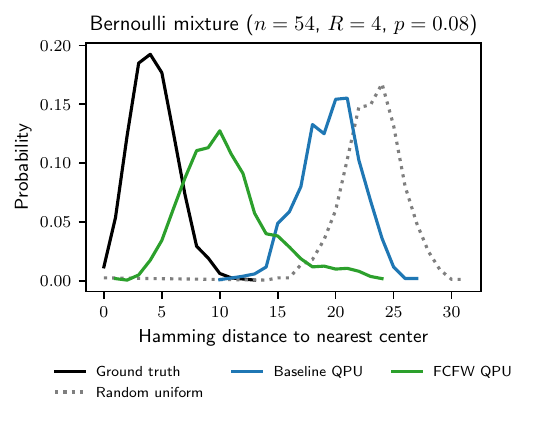}
    \caption{Distribution of the Hamming distance from each sample to its nearest center for the Bernoulli-mixture target with $54$ qubits, $R=4$ and $p=0.08$: ground truth, and the single QCBM baseline and FCFW ensemble on the QPU. The dotted line shows the uniform distribution for reference.}
    \label{fig:hamming_54q_histogram}
\end{figure}

The hardware results in Figure~\ref{fig:hamming_54q_histogram} show that the ensemble's advantage over the first component alone persists at 54 qubits. The FCFW ensemble reduces the mean Hamming distance to the nearest center from $\mu_{d_H} = 19.53$ for the Baseline to $\mu_{d_H} = 10.56$ (ground truth: $4.28$). It also distributes samples more evenly across the target modes (Table~\ref{tab:hamming_distance_metrics}), with $f_{\min} = 0.231$ and $f_{\max} = 0.267$, against $0.166$ and $0.323$ for the Baseline. The fully corrective fit set one of the ten weights to zero at $54$ qubits and two at $20$ qubits.

At 54 qubits the deviation from the ground truth is larger than at 20 qubits. The hardware data alone do not separate QPU noise from the effects of classical optimization and ansatz expressivity.

\section{Discussion}
\label{sec:discussion}
Exact quadratic boosting improved shallow IQP-QCBMs on both sparse topologies tested, heavy-hex and 2D grid. On the 20-qubit benchmarks, heavy-hex and grid ensembles after the fully corrective step lowered exact TVD by 48--83\% relative to compute-matched single circuits. On hardware, the fully corrective ensemble kept the fraction of samples per mode between 0.22 and 0.27 at both 20 and 54 qubits, whereas the first component alone ranged from 0.04 to 0.61 at 20 qubits and from 0.17 to 0.32 at 54 qubits. For the fully connected topology the changes were small and of mixed sign. Training used only classical Monte Carlo Pauli estimators with U-statistic bias corrections, and the QPU was used only for sampling~\cite{recio-armengolTrainClassicalDeploy2026}.

\subsection{Relation to Sequential Frameworks}
\label{sec:discussion_unification}
Our framework relates to three sequential schemes discussed in Section~\ref{sec:background}. It keeps the convex-combination structure of Frank--Wolfe. Like kernel herding~\cite{welling2009herding,chen2012supersampleskernelherding}, which corresponds to Frank--Wolfe with point-mass components~\cite{bachEquivalenceHerdingConditional}, it builds the mixture sequentially, but each new component is a distribution chosen by minimizing the finite-step squared MMD. Like Newton boosting~\cite{chen_xgboost_2016}, it keeps the quadratic term that first-order methods discard, but exactly and in distribution space rather than as a local expansion in prediction space. Classical generative boosting has also retrained generators on reweighted data~\cite{tolstikhin2017adagan} and built mixtures greedily in boosting variational inference~\cite{locatello2018boosting}.

\subsection{Relation to IQP Mixtures}
\label{sec:discussion_mixtures}
Mixtures of IQP circuits have recently been proposed as a way to expand expressivity beyond single shallow circuits. Prior work trains these mixtures jointly, either with uniform weights~\cite{slim2026iqpbornmachinecalorimeter} or with fixed non-uniform weights and mode-separating initializations~\cite{lee_trainability_2026}. In contrast, our approach is sequential, as each component is trained on the exact residual of the current ensemble, and the weights are re-optimized via a quadratic program. The ensemble-repulsion term penalizes overlap with earlier components, encouraging diversity without requiring heuristic branch initializations. This aligns with theoretical results showing that a mixture can outperform its best individual branch only when its components represent distinct distributions~\cite{lee_trainability_2026}.

Furthermore, the deployment paradigm also differs. Prior work has shown that uniform mixtures can be compiled into a single native IQP circuit with hidden ancilla qubits~\cite{slim2026iqpbornmachinecalorimeter}, whereas general non-uniform mixtures require preparing the ancillas in a weighted superposition, which introduces additional state-preparation circuit depth~\cite{lee_trainability_2026}. In principle, our boosted ensemble could also be compiled into a single coherent circuit using similar ancilla-assisted techniques. In the near term, however, evaluating the mixture via classical per-component sampling avoids both ancilla qubit overhead and state-preparation circuits, keeping each executed circuit strictly shallow and native to current hardware.

\subsection{Expressivity and Optimization Dynamics}
The effectiveness of our framework relies on treating the base circuits strictly as weak learners. The heuristic that boosting works best with weak base learners does not by itself explain why boosting stalls for the fully connected topology.

Two factors may contribute. First, for the $P=2$ Hopfield targets the squared MMD of the first fully connected component is already comparable to the finite-dataset sampling noise (Appendix~\ref{sec:appendix_diagnostics}); because operator and circuit sampling only add to this noise, the residual estimated during training is dominated by noise. Second, on all targets the fully connected topology may be harder to optimize from random initialization because of its dense parameter Jacobian. Because of its all-to-all connectivity, parameter updates are highly coupled; a single operator broadcasts its error signal to a wide array of generators simultaneously. This redundancy may cause gradient cross-talk that stalls gradient descent. Sparser topologies, like heavy-hex and grid, may avoid this optimization frustration because their restricted connectivity limits gradient cross-talk, allowing them to function as stable weak learners. This empirical pattern is consistent with recent trainability analyses of IQP-QCBMs, which show that gradient concentration depends on the generator set and kernel spectrum, and that structured topologies with low-weight-biased kernels can avoid exponential suppression~\cite{shen_characterizing_2026}.

Extending warm-start strategies to subsequent boosting components is a natural direction for further improvement. While our current implementation initializes only $m_0$ from the data covariance~\cite{recio-armengolTrainClassicalDeploy2026,lerch_iqp_2026} and later components randomly, informed initializations could be targeted directly at the functional residual. For instance, a new component could be initialized by fitting its 1- and 2-body correlators to those of the signed residual rather than the target data, with a projection step when those moments do not correspond to a probability distribution~\cite{lerch_iqp_2026}, or unsupervised clustering could be used to target high-residual data modes~\cite{lee_trainability_2026}. Such informed initializations could improve gradient-based training and prevent optimization stalls.

\subsection{Scalability and Operator Caching}
\label{sec:discussion_scalability}
To avoid biasing the gradient estimator toward a fixed operator basis, Algorithm~\ref{alg:boosting} dynamically samples a fresh batch of Pauli operators $W_t$ at every optimizer iteration and re-evaluates all historical components. As noted in Section~\ref{sec:complexity}, this results in an $\mathcal{O}(T^2)$ scaling cost. This cost is small for the ten-component ensembles used here and grows quadratically with $T$.

A practical relaxation for future large-scale applications is the use of operator caching. By fixing a static, representative basis of Pauli operators prior to training, the historical ensemble moments $\langle Z_\omega \rangle_{q_{t-1}}$ can be cached and accumulated linearly. Recent work supports this approach: theoretical work establishes that subset-parity supervision acts as a spectral inductive bias for generalization in IQP Born machines~\cite{baumann2026paritysupervisiondrivergeneralization}, while empirical studies demonstrate that restricting training to a finite basis of low-weight physical observables succeeds at scale for highly structured data~\cite{slim2026iqpbornmachinecalorimeter}. By adopting this strategy, the cost of the sequential training loop can be reduced from $\mathcal{O}(T^2)$ to $\mathcal{O}(T)$, with a possible bias toward the chosen operator basis; the fully corrective step still needs the $T\times T$ Gram matrix.

\subsection{Scope and limitations}
\label{sec:discussion_limitations}
\label{sec:discussion_hardness}
The boosting objective accesses each component only through its Pauli-$Z$ moments, so the classical training cost does not depend on whether the components can be sampled efficiently, and IQP families whose sampling is conjectured to be classically hard~\cite{bremner_classical_2011,marshall_improved_2024} can serve as components at the same cost. This hardness does not carry over to the ensemble automatically, and the targets studied here are classically samplable by construction. Across all configurations of Section~\ref{sec:results}, the normalized collision probability $2^n\sum_x q(x)^2$ of the fully corrective ensemble was between $2\times10^{2}$ and $2\times10^{5}$, close to that of the target, whereas anticoncentrated distributions, on which sampling-hardness arguments rely, have values of order one. These benchmarks therefore test expressivity and trainability~\cite{herbst2025limitsquantumgenerativemodels}; a quantum advantage would require targets generated by processes that are themselves hard to simulate classically.

The mixing weight $\alpha_t$ sets the repulsion penalty with which $m_t$ is trained (Proposition~\ref{prop:equivalence}), so the schedule must fix it before training, and strong early repulsion can stall training. Once $m_t$ is fixed, the loss is quadratic in the update weight, and a line search or the fully corrective step can refit it in closed form, but the component remains trained for the prescribed value.

Hyperparameters were selected on the exact TVD that we also report, and the compute-matched single circuit used the learning rate selected for the ensemble. The five-seed retraining varies initialization and data sampling with these hyperparameters fixed.

\section{Conclusions}
\label{sec:conclusions}
In this work, we presented an exact quadratic boosting framework for training quantum generative models under the MMD loss. By replacing the first-order Frank--Wolfe linearization with an exact distribution-space residual, the method balances data fidelity with ensemble diversity without approximation in distribution space. Applied to IQP-QCBMs, the framework yields a fully classical training pipeline---based on classical Monte Carlo Pauli moment estimation and a corrective quadratic program---that produces a hardware-ready ensemble for direct QPU inference.

Our experiments show that scaling quantum models horizontally, through mixtures of shallow circuits, is an effective strategy for near-term hardware. Trading circuit depth for ensemble breadth allows sparse shallow IQP circuits to capture multimodal distributions that compute-matched single circuits of the same topology did not. On classically tractable 20-qubit benchmarks, fully corrective ensembles of heavy-hex and 2D grid circuits reduced the mean exact TVD by up to 83\% relative to compute-matched single-circuit baselines. On the 2D grid, this gain persisted up to $28$ qubits for the Bernoulli mixture with $R=4$, $p=0.08$, using the hyperparameters selected at $20$ qubits.

Several directions remain open. The residual objective depends only on the MMD loss and applies to any generative model, while classical training additionally requires classically estimable Pauli-$Z$ moments (Section~\ref{sec:pauli}). On the efficiency side, the $\mathcal{O}(T^2)$ cost of the sequential training loop can be brought to $\mathcal{O}(T)$ through static operator caching, and fixed mixing-weight schedules can be replaced by adaptive, error-driven step sizes. Moreover, informed initialization strategies, such as applying covariance initialization to the residual distribution, can be explored to improve optimization in subsequent boosting components.

Exact quadratic boosting is a practical route to expressive quantum generative models on near-term hardware: it gains representational power through ensemble breadth rather than circuit depth, with training running entirely classically and quantum hardware used at inference to execute the circuits and draw samples.

\section*{Code Availability}
Code and data used in this work are available at \url{https://github.com/emiliantolo/iqp-boost}.

\section*{Acknowledgments}
E.T. was supported by the MUR National Recovery and Resilience Plan (PNRR) M4C1I4.1,  funded by the European Union under NextGenerationEU. Views and opinions expressed are however those of the author(s) only and do not necessarily reflect those of the European Union or The European Research Executive Agency. Neither the European Union nor the granting authority can be held responsible for them. O.B. is a fellow of Eurecat’s ``Vicente L\'opez'' PhD grant program.

\bibliography{bib}

\appendix

\section{Spectral Decomposition and the Walsh--Hadamard Expansion}
\label{sec:appendix_wh}
This appendix derives the operator-sampling identity Eq.~\eqref{eq:mmd_wh_boxed} that makes the MMD loss tractable over the binary hypercube $\{0,1\}^n$, focusing specifically on the isotropic Gaussian kernel considered in this work.

For any shift-invariant kernel $k(x,y) = f(x \oplus y)$, the Walsh--Hadamard (WH) expansion of the kernel is given by:
\begin{equation}
    k(x,y) = \sum_{\omega \in \{0,1\}^n} \hat{k}(\omega)\,(-1)^{\omega \cdot (x \oplus y)},
    \label{eq:wh_app}
\end{equation}
where the Fourier coefficients $\hat{k}(\omega)$ are computed as:
\begin{equation}
    \hat{k}(\omega) = \frac{1}{2^n}\sum_{z \in \{0,1\}^n} f(z)\,(-1)^{\omega \cdot z}.
    \label{eq:wh_coeffs}
\end{equation}
The positive definiteness of the kernel implies that $\hat{k}(\omega) \geq 0, \ \forall \omega$. Substituting Eq.~\eqref{eq:wh_app} into the $\mathrm{MMD}^2$ definition and collecting the kernel-expectation terms gives:
\begin{equation}
    \mathrm{MMD}^2(p,q) = \sum_{\omega \in \{0,1\}^n} \hat{k}(\omega)\,\bigl(\langle Z_\omega \rangle_p - \langle Z_\omega \rangle_q\bigr)^2,
    \label{eq:mmd_wh_boxed}
\end{equation}
where $\langle Z_\omega \rangle_p = \mathbb{E}_{x \sim p}[(-1)^{\omega \cdot x}]$ represents the WH coefficients of the distribution $p$, corresponding to the Pauli-$Z$ observables. Since $\sum_\omega \hat{k}(\omega) = f(\mathbf{0}) =: C$, the normalized coefficients form a valid discrete probability mass function $P_\sigma(\omega) = \hat{k}(\omega)/C$. This allows Eq.~\eqref{eq:mmd_wh_boxed} to be evaluated as an expectation over operators $\omega$ drawn i.i.d.\ from $P_\sigma$:
\begin{equation}
    \mathrm{MMD}^2(p,q) = C \cdot \mathbb{E}_{\omega \sim P_\sigma}\left[ \bigl(\langle Z_\omega \rangle_p - \langle Z_\omega \rangle_q\bigr)^2 \right].
\end{equation}

Considering the isotropic Gaussian kernel $k(x,y) = \exp(-d_H(x,y)/2\sigma^2)$ on the Hamming distance $d_H$, the bitwise product structure of the kernel gives a factorization of the WH coefficients:
\begin{equation}
    \hat{k}(\omega) = \prod_{i=1}^n \hat{\kappa}(\omega_i),
    \label{eq:single_bit_app}
\end{equation}
where the single-bit coefficients are:
\begin{equation}
    \hat{\kappa}(0) = \tfrac{1 + e^{-1/2\sigma^2}}{2},\;
    \hat{\kappa}(1) = \tfrac{1 - e^{-1/2\sigma^2}}{2}.
\end{equation}
Since the kernel normalization yields $C = 1$, the sampling distribution over operators $P_\sigma$ factorizes into a product of independent Bernoulli distributions over each bit:
\begin{equation}
    \omega_i \sim \mathrm{Bernoulli}(p_\sigma),
    \qquad
    p_\sigma = \frac{1 - e^{-1/2\sigma^2}}{2}.
    \label{eq:bernoulli_pmf_app}
\end{equation}
Sampling an operator string $\omega$ scales as $\mathcal{O}(n)$, where the choice of the kernel bandwidth $\sigma$ controls the expected Hamming weight $\mathbb{E}[|\omega|] = n p_\sigma$, governing the scale of the correlations evaluated by the loss.

\section{Van den Nest's Theorem and Classical Pauli Estimation}
\label{sec:appendix_vdn}
Van den Nest's theorem allows diagonal quantum expectations to be evaluated as classical expectations~\cite{nestSimulatingQuantumComputers2010}, which is what makes operator-sampling MMD tractable classically, avoiding quantum hardware execution during the optimization loop.

For any operator $\omega$, the expectation $\langle Z_\omega \rangle_{m_\theta}$ is a classical Monte-Carlo integral over uniformly-sampled bitstrings, with the gradient w.r.t.\ $\theta$ available in closed form. For an IQP circuit with generators $g_j$ and continuous parameters $\theta_j$, the expectation value of a diagonal Pauli-$Z$ operator string $\omega$ over the circuit output distribution $m_\theta$ maps to an expectation over $z \sim \mathrm{Uniform}(\{0,1\}^{n})$,

\begin{equation}
\begin{split}
\langle Z_\omega \rangle_{m_\theta} &= \mathbb{E}_{z \sim \mathrm{Uniform}}\!\Bigg[ \cos\!\Bigg( \\
&\qquad\qquad \sum_{j} \theta_j\, (-1)^{g_j \cdot z} \left(1 - (-1)^{g_j \cdot \omega}\right) \Bigg) \Bigg].
\end{split}
\label{eq:van_den_nest_app}
\end{equation}
The factor $(1 - (-1)^{g_j \cdot \omega}) \in \{0, 2\}$ is twice the indicator that $Z_{g_j}$ anticommutes with $X^\omega = H^{\otimes n} Z^\omega H^{\otimes n}$, so only those generators contribute.

Because Eq.~\eqref{eq:van_den_nest_app} is a classical expectation of a differentiable function, its analytical gradient $\nabla_\theta \langle Z_\omega \rangle_{m_\theta}$ is accessible in closed form, enabling gradient-based classical optimization via backpropagation~\cite{recioarmengol2025iqpopt}.

\section{Dual-MMD Proof and Self-Energy Interpretation}
\label{sec:appendix_proof}

This appendix provides the proof of Proposition~\ref{prop:equivalence} and the technical details of the self-energy interpretation.

\subsection{Proof of Proposition~\ref{prop:equivalence}}

\begin{proof}[Proof of Proposition~\ref{prop:equivalence}]
Let $p=p_{\mathrm{data}}$, $q=q_{t-1}$, and $a=\alpha_t$. We use the shorthand \[ \mathbb{E}_{r,s}[K] \equiv \mathbb{E}_{x\sim r,\,y\sim s}[K(x,y)], \qquad \mathbb{E}_{r}[K] \equiv \mathbb{E}_{r,r}[K]. \] For \[ q_{\mathrm{new}}=(1-a)q+am, \] the definition of the squared MMD gives
\begin{equation}
    \begin{aligned} \mathcal{L}_{\mathrm{exact}}(m) ={}& \mathbb{E}_{q_{\mathrm{new}}}[K] -2\mathbb{E}_{q_{\mathrm{new}},p}[K] +\mathbb{E}_{p}[K].
    \end{aligned}
\end{equation}
By linearity of expectation with respect to each distribution argument,
\begin{equation}
    \begin{aligned} \mathcal{L}_{\mathrm{exact}}(m) ={}& a^2\mathbb{E}_{m}[K] +2a(1-a)\mathbb{E}_{m,q}[K] \\ &-2a\mathbb{E}_{m,p}[K] +(1-a)^2\mathbb{E}_{q}[K] \\ &-2(1-a)\mathbb{E}_{q,p}[K] +\mathbb{E}_{p}[K].
    \label{eq:exact_loss_expanded}
    \end{aligned}
\end{equation}
On the other hand, setting $\lambda_t=1-a$ and expanding the dual-MMD objective gives
\begin{equation}
    \begin{aligned} \mathcal{L}_{1-a}(m) ={}& \mathrm{MMD}^2(m,p) -(1-a)\mathrm{MMD}^2(m,q) \\ ={}& a\mathbb{E}_{m}[K] +2(1-a)\mathbb{E}_{m,q}[K] \\ &-2\mathbb{E}_{m,p}[K] +\mathbb{E}_{p}[K] \\ &-(1-a)\mathbb{E}_{q}[K].
    \label{eq:expanded_dual}
    \end{aligned}
\end{equation}
Multiplying by $a$ and subtracting the result from Eq.~\eqref{eq:exact_loss_expanded} yields
\begin{equation}
    \begin{aligned} \mathcal{L}_{\mathrm{exact}}(m) -a\mathcal{L}_{1-a}(m) ={}& (1-a)\Bigl( \mathbb{E}_{p}[K] +\mathbb{E}_{q}[K] \\ &\qquad -2\mathbb{E}_{q,p}[K] \Bigr) \\ ={}& (1-a)\mathrm{MMD}^2(p,q).
    \end{aligned}
\end{equation}
Restoring $a=\alpha_t$, $p=p_{\mathrm{data}}$ and $q=q_{t-1}$ gives Eq.~\eqref{eq:exact_residual_decomposition}.
\end{proof}

\subsection{Self-energy and concentration}
Equation~\eqref{eq:expanded_dual} shows that the dual-MMD objective contains the positive self-energy contribution
\begin{equation} (1-\lambda)\mathbb{E}_{m,m}[K].
\end{equation}
For the Gaussian kernel on the binary hypercube, $K(x,x)=1$ and $K(x,y)<1$ whenever $x\neq y$. Consequently,
\begin{equation}
    \begin{aligned} \mathbb{E}_{m,m}[K] &= \sum_{x,y}m(x)m(y)K(x,y) \\ &\leq \sum_{x,y}m(x)m(y) =1.
    \end{aligned}
    \label{eq:self_energy_bound}
\end{equation}
Equality holds if and only if $m$ is a Dirac distribution. Indeed, if $m$ assigns positive probability to two distinct points $x\neq y$, then the corresponding cross-term satisfies $K(x,y)<1$, and the inequality in Eq.~\eqref{eq:self_energy_bound} is strict.

Since $\lambda=1-\alpha_t$ and $\alpha_t>0$, the self-energy coefficient satisfies $1-\lambda=\alpha_t>0$. The self-energy contribution therefore attains its largest possible value for a fully concentrated distribution. Because the objective is minimized, this term acts as a kernel-dependent concentration penalty and explicitly opposes collapse.

This concentration penalty extends beyond the Gaussian kernel: for a characteristic kernel, $(p-q)^T K (p-q) > 0$ for distinct probability vectors $p, q$, so $m^T K m$ is strictly convex on the simplex and every maximizer is a vertex, that is, a Dirac distribution~\cite{sriperumbudur2010hilbert}. This differs fundamentally from the first-order linear oracle, whose unrestricted optimum can always be chosen as a vertex of the probability simplex. The self-energy term does not exclude a Dirac minimizer in every possible problem---for example, when the target distribution is itself deterministic---but it removes the structural requirement that every residual step select a point mass.

\section{Unbiased Dual MMD Estimation via U-Statistics}
\label{sec:appendix_u_stat}
This appendix shows the U-statistic bias correction applied to the functional boosting loss. The dual-MMD objective expands into a linear combination of kernel expectations over the output distribution $m_\theta$ of the active weak learner, the target data $p_{\mathrm{data}}$, and the historical ensemble $q_{t-1}$:
\begin{equation}
\begin{aligned}
    \mathcal{L}_\lambda(\theta) = \ &( 1-\lambda)\mathbb{E}_{m_\theta, m_\theta}[K] \\
    &+ 2\bigl(\lambda\mathbb{E}_{m_\theta, q_{t-1}}[K] - \mathbb{E}_{m_\theta, p_{\mathrm{data}}}[K]\bigr) \\
    &+ \bigl(\mathbb{E}_{p_{\mathrm{data}}, p_{\mathrm{data}}}[K] - \lambda\mathbb{E}_{q_{t-1}, q_{t-1}}[K]\bigr).
    \label{eq:dual_mmd_loss}
\end{aligned}
\end{equation}
When evaluating this empirical objective via classical Monte Carlo, the expectation values inside the Van den Nest framework are approximated by sample means over $S$ uniform draws, $\bar{Z}_\omega = \frac{1}{S}\sum_{s=1}^S Z_\omega^{(s)}$.

Squaring this sample mean to compute the weak learner's internal self-energy term
$\mathbb{E}_{m_\theta, m_\theta}[K]$ introduces a systematic,
non-negligible $\mathcal{O}(1/S)$ statistical bias:
\begin{equation}
    \mathbb{E}\left[ \bar{Z}_\omega^2 \right] = \langle Z_\omega \rangle_{m_\theta}^2 + \frac{\mathrm{Var}(Z_\omega)}{S}.
\end{equation}
To eliminate it, the quadratic component is mapped to an order-two U-statistic~\cite{gretton2012kernel} that removes the diagonal self-interactions:
\begin{equation}
\begin{aligned}
    \hat{U}_2(\omega) &= \frac{1}{S(S-1)} \sum_{s \neq k} Z_\omega^{(s)} Z_\omega^{(k)} \\
    &= \frac{S}{S-1}\left( \bar{Z}_\omega^2 - \frac{1}{S^2}\sum_{s=1}^S \bigl(Z_\omega^{(s)}\bigr)^2 \right).
    \label{eq:u_stat_general}
\end{aligned}
\end{equation}
By linearity of expectation, this correction is applied directly to the model's self-energy term inside the boosting training loss.

Conditional on the training dataset and the current parameters, the Monte Carlo sample sets for the current model distribution $m_\theta$ and the historical ensemble $q_{t-1}$ are drawn independently of each other and of the data, so their cross-products have zero sampling covariance (e.g., $\mathbb{E}[\bar{Z}_\omega^{(m_\theta)}\bar{Z}_\omega^{(p_{\mathrm{data}})}] = \mathbb{E}[\bar{Z}_\omega^{(m_\theta)}]\mathbb{E}[\bar{Z}_\omega^{(p_{\mathrm{data}})}]$). Consequently, the cross-terms representing $\mathbb{E}_{m_\theta, p_{\mathrm{data}}}[K]$ and $\mathbb{E}_{m_\theta, q_{t-1}}[K]$ are unbiased conditional on the dataset and do not receive the U-statistic correction.

While the data self-energy $\mathbb{E}_{p_{\mathrm{data}}, p_{\mathrm{data}}}[K]$ is a constant with respect to the model parameters and does not affect the gradients of $\mathcal{L}_\lambda(\theta)$, its unbiased estimation is required when tracking the exact total loss. The MMD values reported in Section~\ref{sec:experiments} are computed on the training data. The moments are computed from $N$ physical training samples. Since the parity values satisfy $Z_\omega^{(i)} \in \{\pm 1\}$, it follows that $(Z_\omega^{(i)})^2 = 1$ identically. Consequently, the general U-statistic definition from Eq.~\eqref{eq:u_stat_general}
simplifies into a closed form,
\begin{equation}
    \hat{U}_2^{\mathrm{data}}(\omega) = \frac{N\,\bar{Z}_{\omega,\mathrm{data}}^2 - 1}{N - 1}.
\end{equation}

The ensemble self-energy $\mathbb{E}_{q_{t-1},q_{t-1}}[K]$ also requires a bias correction when estimating the total loss or constructing the objective for mixture-weight optimization. For an ensemble distribution $q_{t-1} = \sum_i w_i m_i$, the empirical moment is $\bar{Z}_{\omega,q} = \sum_i w_i \bar{Z}_{\omega,m_i}$. For fixed component parameters and mixture weights, independently generated Monte Carlo samples across components imply
\begin{equation}
   \mathbb{E}\!\left[\bar{Z}_{\omega,m_i}\bar{Z}_{\omega,m_j}\right]
=
\langle Z_\omega\rangle_{m_i}\langle Z_\omega\rangle_{m_j},
\qquad i \neq j.
\end{equation}

Thus, off-diagonal products are unbiased, and only the diagonal terms require correction. Subtracting the estimated variance of each component sample mean, weighted by $w_i^2$, gives
\begin{equation}
\begin{aligned}
\hat{U}_2^{\mathrm{ens}}(\omega)
&= \left(\sum_i w_i \bar{Z}_{\omega,m_i}\right)^2 \\
&\quad + \frac{1}{S-1}\sum_i w_i^2
\left[
\bar{Z}_{\omega,m_i}^{\,2}
- \frac{1}{S}\sum_{s=1}^{S}
\left(Z_{\omega,m_i}^{(s)}\right)^2
\right].
\end{aligned}
\end{equation}
For $S>1$, this estimator is unbiased for $\langle Z_\omega\rangle_{q_{t-1}}^2$ under the stated assumptions. Averaging over the kernel's operator distribution therefore yields an unbiased estimator of the ensemble self-energy.

\section{Variance Reduction via Importance Sampling}
\label{sec:appendix_is}
This appendix describes the history-dependent importance sampler designed to reduce gradient variance in the operator-sampling step.  In Eq.~\eqref{eq:empirical_loss}, the expectation is taken over the distribution $P_\sigma$ defined by the kernel. Sampling operators directly from $P_\sigma$ can lead to high-variance gradient estimates, especially when the loss is dominated by a small subset of Hamming weight classes, wasting computational budget on low-signal gradients. In the case of the isotropic Gaussian kernel, $P_\sigma$ depends only on the operator Hamming weight, so we construct a dynamic proposal distribution $Q_t$ over the weight classes $k \in \{0, \dots, n\}$, writing $P_\sigma(k)$ for the total probability that $P_\sigma$ assigns to the shell of weight $k$. At the beginning of boosting iteration $t$,  we evaluate the mean-squared-residual errors across the weight classes using a fresh batch of operators drawn from $P_\sigma$ at the end of the previous step, on which all components are re-evaluated:
\begin{equation}
    \mathcal{E}_{t-1}(k) = \frac{1}{|W_{t-1}^{(k)}|} \sum_{\omega \in W_{t-1}^{(k)}} \big( \langle Z_\omega \rangle_{p_{\mathrm{data}}} - \langle Z_\omega \rangle_{q_{t-1}} \big)^2,
\end{equation}
where $W_{t-1}^{(k)}$ is the subset of operators in the previous step of Hamming weight $k$. A shell with no sampled operator gets $\mathcal{E}_{t-1}(k)=0$, and if all residuals vanish we set $Q_t=P_\sigma$.  To ensure full support and avoid zero-probability classes,  we define $Q_t$ as a mixture with the base distribution  using a regularization floor $\beta_{\mathrm{IS}} \in (0, 1]$:
\begin{equation}
    Q_t(k) = (1-\beta_{\mathrm{IS}})\frac{P_\sigma(k)\,\mathcal{E}_{t-1}(k)}{\sum_{j=0}^n P_\sigma(j)\,\mathcal{E}_{t-1}(j)} + \beta_{\mathrm{IS}} P_\sigma(k).
\end{equation}
Individual operators $\omega$ are selected uniformly from the shell matching the sampled weight class $k$.  Although $Q_t$ depends on the prior boosting history,  the likelihood-ratio correction scales the loss terms using $r(\omega) = P_\sigma(|\omega|)/Q_t(|\omega|)$, and the weighted sum is divided by the sum of the weights over the operator batch $W_t \sim Q_t$. This self-normalized estimator is consistent, with a bias that vanishes as the batch grows, conditioned on this history. Incorporating both the importance sampling weights  and the exact U-statistic bias correction from Appendix~\ref{sec:appendix_u_stat},  the complete empirical objective minimized by the classical optimizer at step $t$ is given by:
\begin{equation}
\begin{aligned}
\hat{\mathcal{L}}_\lambda(\theta) &= \frac{1}{\sum_{\omega' \in W_t} r(\omega')}\sum_{\omega \in W_t}\!\Bigg[ r(\omega) \bigg( \\
& (1-\lambda)\,\frac{S}{S-1}\Bigl( \bigl(\bar{Z}_\omega^{(m_\theta)}\bigr)^2 - \frac{1}{S^2}\sum_{s=1}^S \bigl(Z_\omega^{(s)}(\theta)\bigr)^2 \Bigr) \\
& + 2\,\bar{Z}_\omega^{(m_\theta)}\big( \lambda\bar{Z}_\omega^{(q_{t-1})} - \bar{Z}_\omega^{(p_{\mathrm{data}})} \big) \bigg) \Bigg].
\label{eq:is_loss_final}
\end{aligned}
\end{equation}
Here $\bar{Z}_\omega^{(\cdot)}$ denotes the Monte Carlo sample mean of each moment.

\section{Diagnostics of the fully corrective step and the finite-dataset sampling noise}
\label{sec:appendix_diagnostics}
We tested the fully corrective QP on every retrained ensemble of Section~\ref{sec:results} ($24$ configurations, $5$ seeds each). For each ensemble we drew $3$ fresh batches of $1024$ operators per bandwidth from $P_\sigma$, with $400$ circuit samples per component, and solved the QP with SLSQP from uniform weights and from $20$ starting points drawn from a flat Dirichlet distribution. For the heavy-hex and 2D-grid ensembles, the U-statistic-corrected Gram matrix was positive definite along the zero-sum directions of the simplex in $239$ of $240$ batches (the exception had a relative eigenvalue of $-4\times10^{-6}$), with a smallest-to-largest eigenvalue ratio between $10^{-4}$ and $3\times10^{-3}$. All starting points gave the same exact TVD to within $1.5\times10^{-4}$, and the fresh batches reproduced the reported FCFW TVD with a mean difference of $10^{-4}$ (standard deviation $0.002$). Without the diagonal correction, the exact TVD changed by at most $0.005$ on average per configuration. For the fully connected ensembles, whose components are nearly identical, the corrected Gram matrix was indefinite in all $120$ batches; every starting point still reached the same solution, which set between $8$ and $9$ of the $10$ weights to zero on average.

To compare each residual with the finite-dataset sampling noise, we computed squared MMDs exactly over all $2^{20}$ states with Eq.~\eqref{eq:mmd_wh_boxed}, averaged over the bandwidths of each configuration. We compare the squared MMD between a model and the target with the standard deviation of the unbiased squared MMD between the target and a training set of the same size, estimated from $50$ fresh training sets. This is a lower bound on the noise of the training estimate, which also includes operator-batch and circuit Monte Carlo noise. Over five seeds, this ratio for the first fully connected component was $0.5$--$2.0$ on the Hopfield target with $P=2$, $\beta=1.5$, $0.9$--$1.5$ with $P=2$, $\beta=2.0$, $9$--$49$ on the $P=1$ targets and $16$--$140$ on the Bernoulli mixtures. For the heavy-hex and 2D-grid topologies, the first component lay $57$--$519$ standard deviations from the target, and the fully corrective ensemble $0.6$--$7.3$ on the Hopfield targets and $3$--$28$ on the Bernoulli mixtures.

\section{Additional results}
\label{sec:additional_results}
Table~\ref{tab:hpo_settings} lists the settings and search space of the hyperparameter optimization of Section~\ref{sec:hpo}. This appendix presents the tables of the generative performance metrics for the 20-qubit experiments described in Section~\ref{sec:experiments}, specifically the Bernoulli-mixture target distributions in Table~\ref{tab:hpo_hamming}, and the Hopfield Boltzmann target distributions in Table~\ref{tab:hpo_hopfield}.

\begin{table*}[htbp]
\caption{Hyperparameter-optimization and retraining settings. Log-uniform parameters are indicated explicitly. The last block lists the fixed settings of the 54-qubit hardware run. Bodyness is the expected Hamming weight of the sampled operators (Appendix~\ref{sec:appendix_wh}); the minimum separation keeps the kernel bandwidths distinct.}
\label{tab:hpo_settings}
\centering
\small
\setlength{\tabcolsep}{4pt}
\begin{tabular}{@{}lll@{}}
\toprule
Category & Setting & Value / Search space \\
\midrule
Fixed & Training examples & $1000$ \\
Fixed & Ensemble size / Adam iterations & $10$ components / $512$ per component \\
Fixed & Standalone baseline iterations & $5120$ \\
Fixed & Monte Carlo circuit samples / Pauli operators & $400$ / $1024$ per optimizer iteration \\
Fixed & Final generated samples & $1000$ \\
Fixed & Initialization & covariance (baseline, first component); random (others) \\
Fixed & HPO seed / startup trials & $42$ / $16$  \\
\midrule
Search & Adam learning rate & $[10^{-3},10^{-1}]$, log-uniform \\
Search & Dynamic importance sampling & $\{\mathrm{false},\mathrm{true}\}$ \\
Search & Importance-sampling coefficient $\beta_{\mathrm{IS}}$ & $[10^{-2},0.2]$, log-uniform \\
Search & Schedule parameters $(\gamma,\tau)$ & $[10^{-2},1]\times[10^{-2},10]$, log-uniform \\
Search & Number of kernels / bodyness interval & $\{1,2,3\}$ / $[0.5,9.9]$ \\
Search & Minimum bodyness separation & $1.5$ \\
\midrule
54-qubit run & Bandwidths / operators & $\sigma\in\{0.5,1.0,2.0\}$ / $2048$ per optimizer iteration \\
54-qubit run & Schedule $(\gamma,\tau)$ / learning rate & $(0.75, 1.0)$ / $0.01$ \\
54-qubit run & Training examples / importance sampling & $1600$ / $\beta_{\mathrm{IS}}=0.05$ \\
\midrule
Reporting & Independent retrainings & $5$ seeds  \\
\bottomrule
\end{tabular}
\end{table*}

\begin{table*}[t]
\centering
\caption{Generative performance metrics (mean $\pm$ standard deviation over 5 independent seeds)  on the 20-qubit Bernoulli-mixture target distributions over four dataset variations.  The table compares a single-circuit baseline against the exact boosted ensemble  (before and after FCFW) across three circuit topologies (heavy-hex, 2D grid, and fully connected).  Results are evaluated using exact TVD (TVD$_{\text{exact}}$),  TVD between the target and model Hamming distance histograms (TVD$_{d_H}$),  and the MMD loss for targets with varying numbers of modes ($R$) and bit-flip probability ($p$). MMD is the U-statistic estimate of the squared MMD on the training data under the bandwidths selected for each configuration; it can be negative and is not comparable across configurations. Hyperparameters for each dataset variation were determined via HPO, and held constant across all seeds.  Bold values indicate the best-performing model for each configuration.} 
\label{tab:hpo_hamming}
\small
\setlength{\tabcolsep}{8pt}
\begin{tabular}{llccc}
\toprule
Variation & Model & \multicolumn{3}{c}{Topology} \\
\cmidrule{3-5}
 & & Heavy-hex & 2D grid & Fully connected \\
\midrule
\multicolumn{5}{c}{\textbf{TVD$_{\text{exact}}$}} \\
\midrule
$R=4$, $p=0.08$ & Baseline & $\phantom{-}0.8259\pm0.0069$ & $\phantom{-}0.8500\pm0.0071$ & $\phantom{-}0.5751\pm0.0030$ \\
$R=4$, $p=0.08$ & Ensemble & $\phantom{-}0.2818\pm0.0116$ & $\phantom{-}0.2726\pm0.0131$ & $\phantom{-}0.5777\pm0.0024$ \\
$R=4$, $p=0.08$ & FCFW & $\phantom{-}0.2137\pm0.0161$ & $\mathbf{\phantom{-}0.2088}\pm\mathbf{0.0132}$ & $\phantom{-}0.5761\pm0.0024$ \\
\cmidrule{2-5}
$R=4$, $p=0.12$ & Baseline & $\phantom{-}0.7800\pm0.0027$ & $\phantom{-}0.7700\pm0.0010$ & $\phantom{-}0.5587\pm0.0208$ \\
$R=4$, $p=0.12$ & Ensemble & $\phantom{-}0.2788\pm0.0217$ & $\phantom{-}0.2689\pm0.0059$ & $\phantom{-}0.5531\pm0.0228$ \\
$R=4$, $p=0.12$ & FCFW & $\mathbf{\phantom{-}0.2123}\pm\mathbf{0.0221}$ & $\phantom{-}0.2243\pm0.0167$ & $\phantom{-}0.5391\pm0.0221$ \\
\cmidrule{2-5}
$R=8$, $p=0.08$ & Baseline & $\phantom{-}0.8777\pm0.0038$ & $\phantom{-}0.8715\pm0.0028$ & $\phantom{-}0.6961\pm0.0117$ \\
$R=8$, $p=0.08$ & Ensemble & $\phantom{-}0.4554\pm0.0187$ & $\phantom{-}0.4481\pm0.0217$ & $\phantom{-}0.7016\pm0.0105$ \\
$R=8$, $p=0.08$ & FCFW & $\mathbf{\phantom{-}0.4097}\pm\mathbf{0.0336}$ & $\phantom{-}0.4142\pm0.0197$ & $\phantom{-}0.7013\pm0.0104$ \\
\cmidrule{2-5}
$R=8$, $p=0.12$ & Baseline & $\phantom{-}0.8266\pm0.0076$ & $\phantom{-}0.8125\pm0.0062$ & $\phantom{-}0.6202\pm0.0223$ \\
$R=8$, $p=0.12$ & Ensemble & $\phantom{-}0.4202\pm0.0152$ & $\phantom{-}0.4426\pm0.0102$ & $\phantom{-}0.6315\pm0.0128$ \\
$R=8$, $p=0.12$ & FCFW & $\mathbf{\phantom{-}0.3904}\pm\mathbf{0.0307}$ & $\phantom{-}0.4198\pm0.0175$ & $\phantom{-}0.6309\pm0.0130$ \\
\midrule
\multicolumn{5}{c}{\textbf{TVD$_{d_H}$}} \\
\midrule
$R=4$, $p=0.08$ & Baseline & $\phantom{-}0.6639\pm0.0151$ & $\phantom{-}0.7279\pm0.0156$ & $\phantom{-}0.4785\pm0.0196$ \\
$R=4$, $p=0.08$ & Ensemble & $\phantom{-}0.1716\pm0.0141$ & $\phantom{-}0.1591\pm0.0129$ & $\phantom{-}0.4903\pm0.0017$ \\
$R=4$, $p=0.08$ & FCFW & $\phantom{-}0.0715\pm0.0224$ & $\mathbf{\phantom{-}0.0667}\pm\mathbf{0.0143}$ & $\phantom{-}0.4880\pm0.0019$ \\
\cmidrule{2-5}
$R=4$, $p=0.12$ & Baseline & $\phantom{-}0.6086\pm0.0048$ & $\phantom{-}0.6028\pm0.0062$ & $\phantom{-}0.4185\pm0.0418$ \\
$R=4$, $p=0.12$ & Ensemble & $\phantom{-}0.1744\pm0.0218$ & $\phantom{-}0.1537\pm0.0074$ & $\phantom{-}0.4187\pm0.0421$ \\
$R=4$, $p=0.12$ & FCFW & $\mathbf{\phantom{-}0.0642}\pm\mathbf{0.0220}$ & $\phantom{-}0.0769\pm0.0146$ & $\phantom{-}0.3917\pm0.0460$ \\
\cmidrule{2-5}
$R=8$, $p=0.08$ & Baseline & $\phantom{-}0.7623\pm0.0268$ & $\phantom{-}0.7536\pm0.0177$ & $\phantom{-}0.5410\pm0.0350$ \\
$R=8$, $p=0.08$ & Ensemble & $\phantom{-}0.3148\pm0.0191$ & $\phantom{-}0.3186\pm0.0184$ & $\phantom{-}0.5501\pm0.0383$ \\
$R=8$, $p=0.08$ & FCFW & $\mathbf{\phantom{-}0.1927}\pm\mathbf{0.0458}$ & $\phantom{-}0.2453\pm0.0184$ & $\phantom{-}0.5481\pm0.0382$ \\
\cmidrule{2-5}
$R=8$, $p=0.12$ & Baseline & $\phantom{-}0.6453\pm0.0392$ & $\phantom{-}0.6599\pm0.0168$ & $\phantom{-}0.4379\pm0.0353$ \\
$R=8$, $p=0.12$ & Ensemble & $\phantom{-}0.2645\pm0.0120$ & $\phantom{-}0.2996\pm0.0088$ & $\phantom{-}0.4640\pm0.0169$ \\
$R=8$, $p=0.12$ & FCFW & $\mathbf{\phantom{-}0.1504}\pm\mathbf{0.0506}$ & $\phantom{-}0.2224\pm0.0189$ & $\phantom{-}0.4551\pm0.0174$ \\
\midrule
\multicolumn{5}{c}{\textbf{MMD}} \\
\midrule
$R=4$, $p=0.08$ & Baseline & $\phantom{-}0.0305\pm0.0007$ & $\phantom{-}0.0341\pm0.0010$ & $\phantom{-}0.0167\pm0.0008$ \\
$R=4$, $p=0.08$ & Ensemble & $\phantom{-}0.0015\pm0.0005$ & $\phantom{-}0.0011\pm0.0006$ & $\phantom{-}0.0170\pm0.0005$ \\
$R=4$, $p=0.08$ & FCFW & $-0.0004\pm0.0002$ & $-0.0004\pm0.0002$ & $\phantom{-}0.0165\pm0.0007$ \\
\cmidrule{2-5}
$R=4$, $p=0.12$ & Baseline & $\phantom{-}0.0100\pm0.0006$ & $\phantom{-}0.0114\pm0.0006$ & $\phantom{-}0.0033\pm0.0003$ \\
$R=4$, $p=0.12$ & Ensemble & $\phantom{-}0.0006\pm0.0005$ & $\phantom{-}0.0001\pm0.0001$ & $\phantom{-}0.0041\pm0.0005$ \\
$R=4$, $p=0.12$ & FCFW & $-0.0002\pm0.0000$ & $-0.0003\pm0.0001$ & $\phantom{-}0.0032\pm0.0005$ \\
\cmidrule{2-5}
$R=8$, $p=0.08$ & Baseline & $\phantom{-}0.0145\pm0.0003$ & $\phantom{-}0.0139\pm0.0004$ & $\phantom{-}0.0090\pm0.0004$ \\
$R=8$, $p=0.08$ & Ensemble & $\phantom{-}0.0024\pm0.0008$ & $\phantom{-}0.0031\pm0.0007$ & $\phantom{-}0.0089\pm0.0005$ \\
$R=8$, $p=0.08$ & FCFW & $\phantom{-}0.0012\pm0.0010$ & $\phantom{-}0.0023\pm0.0012$ & $\phantom{-}0.0089\pm0.0004$ \\
\cmidrule{2-5}
$R=8$, $p=0.12$ & Baseline & $\phantom{-}0.0030\pm0.0001$ & $\phantom{-}0.0038\pm0.0001$ & $\phantom{-}0.0039\pm0.0005$ \\
$R=8$, $p=0.12$ & Ensemble & $\phantom{-}0.0003\pm0.0001$ & $\phantom{-}0.0007\pm0.0002$ & $\phantom{-}0.0040\pm0.0006$ \\
$R=8$, $p=0.12$ & FCFW & $-0.0000\pm0.0001$ & $\phantom{-}0.0004\pm0.0002$ & $\phantom{-}0.0039\pm0.0005$ \\
\bottomrule
\end{tabular}
\end{table*}

\begin{table*}[t]
\centering
\caption{Generative performance metrics (mean $\pm$ standard deviation over 5 independent seeds) 
on the 20-qubit Hopfield Boltzmann target distributions over four dataset variations. 
The table compares a single-circuit baseline against the exact boosted ensemble 
(before and after FCFW) across three circuit topologies (heavy-hex, 2D grid, and fully connected). 
Results are evaluated using exact TVD (TVD$_{\text{exact}}$), 
TVD between the target and model energy histograms (TVD$_{\text{energy}}$), 
and the MMD loss for targets with varying numbers of stored patterns ($P$) and inverse temperature ($\beta$). MMD is the U-statistic estimate of the squared MMD on the training data under the bandwidths selected for each configuration; it can be negative and is not comparable across configurations. 
Hyperparameters for each dataset variation were determined via HPO, and held constant across all seeds. 
Bold values indicate the best-performing model for each configuration.}    
\label{tab:hpo_hopfield}
\small
\setlength{\tabcolsep}{8pt}
\begin{tabular}{llccc}
\toprule
Variation & Model & \multicolumn{3}{c}{Topology} \\
\cmidrule{3-5}
 & & Heavy-hex & 2D grid & Fully connected \\
\midrule
\multicolumn{5}{c}{\textbf{TVD$_{\text{exact}}$}} \\
\midrule
$P=1$, $\beta=1.5$ & Baseline & $\phantom{-}0.7010\pm0.0112$ & $\phantom{-}0.8068\pm0.0242$ & $\phantom{-}0.2773\pm0.0085$ \\
$P=1$, $\beta=1.5$ & Ensemble & $\phantom{-}0.1902\pm0.0089$ & $\phantom{-}0.1635\pm0.0040$ & $\phantom{-}0.2825\pm0.0095$ \\
$P=1$, $\beta=1.5$ & FCFW & $\phantom{-}0.1658\pm0.0103$ & $\mathbf{\phantom{-}0.1405}\pm\mathbf{0.0077}$ & $\phantom{-}0.2800\pm0.0095$ \\
\cmidrule{2-5}
$P=1$, $\beta=2.0$ & Baseline & $\phantom{-}0.5587\pm0.0227$ & $\phantom{-}0.5523\pm0.0114$ & $\phantom{-}0.5461\pm0.0543$ \\
$P=1$, $\beta=2.0$ & Ensemble & $\phantom{-}0.1453\pm0.0291$ & $\phantom{-}0.1460\pm0.0175$ & $\phantom{-}0.5398\pm0.0336$ \\
$P=1$, $\beta=2.0$ & FCFW & $\mathbf{\phantom{-}0.1070}\pm\mathbf{0.0153}$ & $\phantom{-}0.1211\pm0.0054$ & $\phantom{-}0.5295\pm0.0359$ \\
\cmidrule{2-5}
$P=2$, $\beta=1.5$ & Baseline & $\phantom{-}0.9181\pm0.0042$ & $\phantom{-}0.6909\pm0.0009$ & $\phantom{-}0.2112\pm0.0122$ \\
$P=2$, $\beta=1.5$ & Ensemble & $\phantom{-}0.2346\pm0.0253$ & $\phantom{-}0.2054\pm0.0012$ & $\phantom{-}0.2111\pm0.0170$ \\
$P=2$, $\beta=1.5$ & FCFW & $\phantom{-}0.2161\pm0.0181$ & $\mathbf{\phantom{-}0.1895}\pm\mathbf{0.0038}$ & $\phantom{-}0.2124\pm0.0165$ \\
\cmidrule{2-5}
$P=2$, $\beta=2.0$ & Baseline & $\phantom{-}0.8135\pm0.0046$ & $\phantom{-}0.9308\pm0.0307$ & $\phantom{-}0.1002\pm0.0036$ \\
$P=2$, $\beta=2.0$ & Ensemble & $\phantom{-}0.2394\pm0.0287$ & $\phantom{-}0.1942\pm0.0142$ & $\phantom{-}0.0992\pm0.0042$ \\
$P=2$, $\beta=2.0$ & FCFW & $\phantom{-}0.2032\pm0.0265$ & $\phantom{-}0.1710\pm0.0101$ & $\mathbf{\phantom{-}0.0977}\pm\mathbf{0.0040}$ \\
\midrule
\multicolumn{5}{c}{\textbf{TVD$_{\text{energy}}$}} \\
\midrule
$P=1$, $\beta=1.5$ & Baseline & $\phantom{-}0.4361\pm0.0237$ & $\phantom{-}0.7216\pm0.0647$ & $\phantom{-}0.2692\pm0.0094$ \\
$P=1$, $\beta=1.5$ & Ensemble & $\phantom{-}0.0551\pm0.0126$ & $\phantom{-}0.0610\pm0.0116$ & $\phantom{-}0.2747\pm0.0098$ \\
$P=1$, $\beta=1.5$ & FCFW & $\phantom{-}0.0395\pm0.0069$ & $\mathbf{\phantom{-}0.0319}\pm\mathbf{0.0082}$ & $\phantom{-}0.2729\pm0.0098$ \\
\cmidrule{2-5}
$P=1$, $\beta=2.0$ & Baseline & $\phantom{-}0.4243\pm0.0305$ & $\phantom{-}0.4323\pm0.0223$ & $\phantom{-}0.4940\pm0.0217$ \\
$P=1$, $\beta=2.0$ & Ensemble & $\phantom{-}0.0705\pm0.0382$ & $\phantom{-}0.0636\pm0.0060$ & $\phantom{-}0.5168\pm0.0261$ \\
$P=1$, $\beta=2.0$ & FCFW & $\mathbf{\phantom{-}0.0275}\pm\mathbf{0.0192}$ & $\phantom{-}0.0370\pm0.0043$ & $\phantom{-}0.5053\pm0.0263$ \\
\cmidrule{2-5}
$P=2$, $\beta=1.5$ & Baseline & $\phantom{-}0.8734\pm0.0100$ & $\phantom{-}0.4621\pm0.0178$ & $\phantom{-}0.0753\pm0.0127$ \\
$P=2$, $\beta=1.5$ & Ensemble & $\phantom{-}0.0569\pm0.0136$ & $\phantom{-}0.0490\pm0.0063$ & $\phantom{-}0.0792\pm0.0086$ \\
$P=2$, $\beta=1.5$ & FCFW & $\phantom{-}0.0537\pm0.0183$ & $\mathbf{\phantom{-}0.0417}\pm\mathbf{0.0105}$ & $\phantom{-}0.0757\pm0.0090$ \\
\cmidrule{2-5}
$P=2$, $\beta=2.0$ & Baseline & $\phantom{-}0.6682\pm0.0181$ & $\phantom{-}0.9061\pm0.0409$ & $\mathbf{\phantom{-}0.0377}\pm\mathbf{0.0037}$ \\
$P=2$, $\beta=2.0$ & Ensemble & $\phantom{-}0.1324\pm0.0149$ & $\phantom{-}0.0650\pm0.0138$ & $\phantom{-}0.0416\pm0.0049$ \\
$P=2$, $\beta=2.0$ & FCFW & $\phantom{-}0.1018\pm0.0189$ & $\phantom{-}0.0467\pm0.0109$ & $\phantom{-}0.0391\pm0.0061$ \\
\midrule
\multicolumn{5}{c}{\textbf{MMD}} \\
\midrule
$P=1$, $\beta=1.5$ & Baseline & $\phantom{-}0.0706\pm0.0046$ & $\phantom{-}0.0575\pm0.0027$ & $\phantom{-}0.0042\pm0.0018$ \\
$P=1$, $\beta=1.5$ & Ensemble & $-0.0004\pm0.0001$ & $\phantom{-}0.0001\pm0.0003$ & $\phantom{-}0.0035\pm0.0005$ \\
$P=1$, $\beta=1.5$ & FCFW & $-0.0006\pm0.0001$ & $-0.0005\pm0.0001$ & $\phantom{-}0.0035\pm0.0005$ \\
\cmidrule{2-5}
$P=1$, $\beta=2.0$ & Baseline & $\phantom{-}0.1309\pm0.0072$ & $\phantom{-}0.1248\pm0.0068$ & $\phantom{-}0.0116\pm0.0014$ \\
$P=1$, $\beta=2.0$ & Ensemble & $\phantom{-}0.0017\pm0.0020$ & $\phantom{-}0.0013\pm0.0012$ & $\phantom{-}0.0126\pm0.0008$ \\
$P=1$, $\beta=2.0$ & FCFW & $-0.0008\pm0.0002$ & $-0.0004\pm0.0005$ & $\phantom{-}0.0118\pm0.0011$ \\
\cmidrule{2-5}
$P=2$, $\beta=1.5$ & Baseline & $\phantom{-}0.0409\pm0.0015$ & $\phantom{-}0.0197\pm0.0011$ & $-0.0003\pm0.0003$ \\
$P=2$, $\beta=1.5$ & Ensemble & $\phantom{-}0.0010\pm0.0004$ & $-0.0002\pm0.0001$ & $-0.0001\pm0.0003$ \\
$P=2$, $\beta=1.5$ & FCFW & $-0.0003\pm0.0001$ & $-0.0004\pm0.0002$ & $-0.0003\pm0.0004$ \\
\cmidrule{2-5}
$P=2$, $\beta=2.0$ & Baseline & $\phantom{-}0.0684\pm0.0027$ & $\phantom{-}0.0730\pm0.0021$ & $-0.0002\pm0.0002$ \\
$P=2$, $\beta=2.0$ & Ensemble & $\phantom{-}0.0033\pm0.0021$ & $\phantom{-}0.0015\pm0.0011$ & $-0.0000\pm0.0003$ \\
$P=2$, $\beta=2.0$ & FCFW & $-0.0000\pm0.0006$ & $-0.0003\pm0.0002$ & $\phantom{-}0.0000\pm0.0003$ \\
\bottomrule
\end{tabular}
\end{table*}

\end{document}